\documentclass[aps,onecolumn,11pt,amsmath,amssymb,nofootinbib,notitlepage]{revtex4-2}
\usepackage{amsthm}
\providecommand{\mathds}[1]{\mathrm{1}\mskip-4.5mu\mathrm{l}}
\usepackage{bm}
\usepackage[colorlinks=true,allcolors=blue]{hyperref}

\newtheorem{theorem}{Theorem}
\newtheorem{proposition}[theorem]{Proposition}
\newtheorem{lemma}[theorem]{Lemma}
\newtheorem{corollary}[theorem]{Corollary}
\theoremstyle{definition}
\newtheorem{definition}[theorem]{Definition}
\theoremstyle{remark}
\newtheorem{remark}[theorem]{Remark}
\newtheorem*{theoremA}{Theorem A}
\newtheorem*{theoremB}{Theorem B}
\newtheorem*{theoremC}{Theorem C}

\begin{document}

\title{Lorentzian sections of para-Hermitian manifolds: a dimensional obstruction and a sharp transversality criterion}

\author{G. Kletetschka}
\email{gkletetschka@alaska.edu}
\homepage{https://orcid.org/0000-0002-0645-9037}
\affiliation{Faculty of Science, Charles University, Prague, Czech Republic}
\affiliation{Geophysical Institute, University of Alaska Fairbanks, Fairbanks, Alaska 99775, USA}

\date{\today}

\begin{abstract}
A para-Hermitian structure on a $2n$-dimensional manifold is a product structure $K$, $K^{2}=\mathds{1}$, whose eigendistributions $V_{\pm}$ have rank $n$, together with a metric $g$ satisfying $g(K\cdot,K\cdot)=-g$. Then $V_{\pm}$ are totally isotropic and $g$ has neutral signature $(n,n)$. We study the metrics induced by compatible $g$ on a $D$-dimensional submanifold $\Sigma$ and prove a dichotomy. If $D>n$, then $\dim(T\Sigma\cap V_{\pm})\geq D-n$ at every point, so $\Sigma$ carries null directions determined by $K$ and $\Sigma$ alone. If $T\Sigma$ meets $V_{+}$ and $V_{-}$ only in zero, the condition for $\Sigma$ to be free of $g$-independent null directions, then $D\leq n$, every nondegenerate symmetric bilinear form on $T\Sigma$ is induced, locally, by a compatible $g$, and for $D=n$ the stabilizer of $\Sigma$ in the $K$-preserving diffeomorphisms acts on $\Sigma$, locally, as its full diffeomorphism group. A four-dimensional Lorentzian section free of $g$-independent null directions therefore requires $n\geq 4$. For the flat model with $n=3$ and a linear four-dimensional section, the induced metrics form an eight-function family satisfying two identities, the identity component of the stabilizer of the section in $\operatorname{Aut}(h,K)\cong\operatorname{GL}(3,\mathbb{R})$ is $SO(2)\times SO(1,1)$, and every static induced metric is either conformally flat or has a light cone anisotropic about a fixed axis. The quadratic invariants of the compatibility defect built from $g$ and $K$ form a one-dimensional space, spanned by a form of signature $(6,6)$. Every kinetic form built from $g$ and $K$ is proportional to it on the defect directions, so that six of the twelve defect modes are ghosts; relative to a positive-definite kinetic form, which requires an auxiliary structure, the resulting potential is unbounded below along six directions. We discuss the consequences for proposals that impose para-Hermitian compatibility on a spacetime metric.
\end{abstract}

\maketitle

\section{Introduction}\label{s1}

Para-complex and para-Hermitian geometry is a classical subject \cite{refLib,ref1,refKK}. A para-Hermitian manifold $(\mathcal{M},K,g)$ carries a product structure $K$ with $K^{2}=\mathds{1}$ whose eigendistributions $V_{\pm}$ have equal rank, and a metric $g$ that is anti-invariant, $g(K\cdot,K\cdot)=-g$; when the fundamental form $\omega=g(K\cdot,\cdot)$ is closed the manifold is para-K\"ahler, equivalently bi-Lagrangian \cite{ref2,refAMT,ref12}. Para-K\"ahler manifolds carry a pair of parallel Lagrangian distributions and so belong to the Walker and K\"unneth families \cite{ref13,ref11,refWalker,ref15}. The same structures have entered mathematical physics through double field theory, generalized T-duality and Born geometry \cite{ref4,ref6,refVais13,ref3,refFLM,ref5,ref14,ref15}. In those applications the para-Hermitian structure lives on a doubled configuration space, the neutral metric $\eta$ restricts to zero on the physical section, and the physical metric is read off a second, positive-definite generalized metric $\mathcal{H}$.

This paper studies the opposite situation, in which the compatible metric $g$ is itself the object restricted to a submanifold. The question is geometric: given a $D$-dimensional submanifold $\Sigma$ of a $2n$-dimensional para-Hermitian manifold, which symmetric bilinear forms arise as $g|_{\Sigma}$, and which features of $g|_{\Sigma}$ are fixed by $(K,\Sigma)$ alone? It is motivated by proposals, including earlier work of the author \cite{ref7}, in which para-Hermitian compatibility is imposed on a dynamical spacetime metric and four-dimensional Lorentzian geometry is to be recovered on a section, and by related constructions with three temporal dimensions \cite{ref8,ref9,ref10}. The answer is controlled by a dimension count, and we make it precise.

\paragraph*{Main results.}
Write $V_{\pm}$ for the eigendistributions of $K$ and $\mathcal{C}$ for the compatibility condition $K^{T}gK=-g$.

\begin{theoremA}[dichotomy; Theorems~\ref{r9} and \ref{r12}, Corollary~\ref{r13}, Remark~\ref{r15}]
Let $\Sigma\subset\mathcal{M}^{2n}$ be a submanifold of dimension $D$. A tangent vector is null for every compatible $g$ if and only if it lies in $V_{+}\cup V_{-}$. If $D>n$, then at every point $\dim(V_{\pm}\cap T\Sigma)\geq D-n$. If $T\Sigma\cap V_{\pm}=0$, then $D\leq n$, $T\Sigma$ is the graph of an injective linear map from a $D$-plane $W\subseteq V_{+}$ to $V_{-}$, and every nondegenerate symmetric bilinear form on $T\Sigma$ is induced by a compatible $g$, locally and, for $D=n$, globally along $\Sigma$; for $D=n$ and integrable $K$ the stabilizer of $\Sigma$ in the group of $K$-preserving diffeomorphisms induces, locally, $\operatorname{Diff}(\Sigma)$.
\end{theoremA}

\noindent In particular a four-dimensional Lorentzian section free of $g$-independent null directions requires $n\geq 4$, and $n=3$ is the unique case in which a four-dimensional section is both proper and obstructed (Corollary~\ref{r13}, Remark~\ref{r14}).

\begin{theoremB}[the flat model, $n=3$; Theorems~\ref{r11} and \ref{r17}, Corollaries~\ref{r10} and \ref{r18}]
Let $(h,K)$ be the flat para-Hermitian structure on $\mathbb{R}^{3,3}$ and $\Sigma$ the linear four-dimensional section of Sec.~\ref{s2}. The metrics induced on $\Sigma$ by compatible $g$ satisfy the two identities \eqref{e12} and form an eight-function family; the identity component of the stabilizer of $\Sigma$ in $\operatorname{Aut}(h,K)\cong\operatorname{GL}(3,\mathbb{R})$ is $SO(2)\times SO(1,1)$, the stabilizer of a pair of null rays; the vector field $\partial_{T}$ is timelike wherever the spatial metric is positive definite; and every static induced metric is either conformally flat or has a light cone anisotropic about a fixed axis.
\end{theoremB}

\begin{theoremC}[Proposition~\ref{r24}, Theorem~\ref{r25}]
The scalars quadratic in the compatibility defect $M=K^{T}gK+g$ built from $M$, $g^{-1}$ and $K$ form a one-dimensional space, spanned by $\mathcal{I}=\operatorname{tr}[(g^{-1}M)^{2}]$, a quadratic form of signature $(6,6)$ on the twelve-dimensional space of defects. A kinetic form for $K$ built from $g$ and $K$ alone and nondegenerate on the defect directions is proportional there to $\delta K\mapsto\mathcal{I}(\delta M)$, so that six of the twelve defect modes are ghosts; relative to a positive-definite kinetic form, which requires an auxiliary structure, the potential $\mu^{4}\mathcal{I}$ is unbounded below along six directions for either sign of $\mu^{4}$.
\end{theoremC}

\paragraph*{What is standard and what is new.}
Neutral signature, the isotropy of $V_{\pm}$, the bi-Lagrangian foliation and its leafwise automorphisms (Secs.~\ref{s3.1}--\ref{s3.3} and Proposition~\ref{r16}) are standard \cite{ref1,ref2,ref12}; we include short proofs to fix notation. Several consequences for the flat model of Ref.~\onlinecite{ref7} (the fixed null rays, the identity component of the stabilizer of the section, the static dichotomy, the timelike character of $\partial_{T}$, the residual diffeomorphism group and the Kaluza--Klein results of Appendix~\ref{s8}) were stated with short proofs in the author's erratum to that paper \cite{refCorr}; here they follow from the general results of Sec.~\ref{s3.4}. The new content is the analysis of sections: the dichotomy of Theorem~A with the characterization of $g$-independent null directions, the complete description of the induced metrics and of the full stabilizer in the flat model, and the classification of quadratic defect invariants. The physical reading of these results (Sec.~\ref{s5.3} onwards and Appendix~\ref{s8}) is that para-Hermitian compatibility, imposed on the metric seen by light and matter on a section of dimension exceeding half the bulk dimension, fixes null directions of that metric independently of the matter content; the constructions in which para-Hermitian geometry succeeds place the physical metric in a different object.

\paragraph*{Assumptions.}
Sections~\ref{s2}--\ref{s6} use only the compatibility condition, and Sec.~\ref{s7} adds a kinetic term for $K$. The results of Secs.~\ref{s3.1}--\ref{s3.6} are exact: they hold for every compatible metric and in every gauge. Staticity enters only in Corollary~\ref{r10}(iv), in Sec.~\ref{s6} and in Sec.~\ref{s5.3}; the weak-field expansion enters only in Sec.~\ref{s5.3}. Appendix~\ref{s8} uses, in addition, a Kaluza--Klein ansatz and the signature of the fiber metric.

\paragraph*{Organization.}
Section~\ref{s2} fixes conventions and the flat model. Section~\ref{s3} collects the algebraic facts on compatible metrics. Section~\ref{s3.4} proves the dichotomy for sections. Section~\ref{s4} computes the $K$-preserving diffeomorphisms and the stabilizer of the linear section, and Sec.~\ref{s5} the induced metrics on it. Section~\ref{s6} treats the invariant (plus-sign) condition, Sec.~\ref{s7} the quadratic invariants of the defect, and Sec.~\ref{s5.3} the weak-field consequences. Appendix~\ref{s8} treats Kaluza--Klein reduction on a timelike fiber, and Appendix~\ref{sApp7} records the relation of the results to Ref.~\onlinecite{ref7} and its erratum \cite{refCorr}.

\section{Conventions and the flat model}\label{s2}

\begin{definition}\label{def:pH}
An almost para-complex (product) structure on a manifold $\mathcal{M}$ of dimension $2n$ is a $(1,1)$-tensor field $K$ with $K^{2}=\mathds{1}$ whose eigendistributions $V_{\pm}=\ker(K\mp\mathds{1})$ both have rank $n$, equivalently $\operatorname{tr}K=0$. It is integrable if its Nijenhuis tensor $\mathcal{N}_{K}$ vanishes, equivalently if $V_{+}$ and $V_{-}$ are both involutive; $\mathcal{M}$ then carries two transverse foliations, tangent to $V_{+}$ and $V_{-}$, and adapted local coordinates $(u,v)$ with $V_{+}=\operatorname{span}\{\partial_{u}\}$ and $V_{-}=\operatorname{span}\{\partial_{v}\}$. A pseudo-Riemannian metric $g$ is compatible with $K$ if $g(KX,KY)=-g(X,Y)$ for all $X,Y$, written in matrix form as $K^{T}gK=-g$. The triple $(\mathcal{M},K,g)$ is an almost para-Hermitian manifold, and a para-Hermitian manifold when $K$ is integrable \cite{ref1,ref2,ref12}.
\end{definition}

Compatibility forces each eigendistribution to be totally isotropic (Lemma~\ref{r4}): $g$ pairs $V_{+}$ with $V_{-}$ and vanishes on each of them. A nondegenerate compatible metric therefore contains positive and negative directions in equal number (Theorem~\ref{r6}). Throughout, a section is an embedded submanifold $\Sigma\subset\mathcal{M}$ and $\widehat{g}=g|_{\Sigma}$ denotes the induced symmetric bilinear form. We call $\Sigma$ transverse to $V_{\pm}$ if $T\Sigma\cap V_{\pm}=0$ at every point; for $D\leq n$ this is the general-position condition, and for $D=n$ it coincides with ordinary transversality. Lemma~\ref{r4} through Corollary~\ref{r13} are pointwise statements and hold for every almost para-Hermitian manifold. The explicit computations use the following flat model.

\paragraph*{C1 (coordinates and block notation).}

Rescale to length, \(\tau_{k} \equiv c\, t_{k}\). Basis order \((\partial_{x_{1}},\partial_{x_{2}},\partial_{x_{3}},\allowbreak\partial_{\tau_{1}},\partial_{\tau_{2}},\partial_{\tau_{3}})\). All \(6 \times 6\) matrices are written in \(3 \times 3\) blocks with respect to this split, and \(\mathds{1}_{3}\) denotes the \(3 \times 3\) identity.

\paragraph*{C2 (flat para-Hermitian form).}

\(h = \sum_{k = 1}^{3}\left( dx_{k}^{2} - d\tau_{k}^{2} \right) = \begin{pmatrix}
\mathds{1}_{3} & 0 \\
0 & - \mathds{1}_{3}
\end{pmatrix}.\)

\paragraph*{C3 (para-complex structure).}

\(K = \begin{pmatrix}
0 & \mathds{1}_{3} \\
\mathds{1}_{3} & 0
\end{pmatrix},\quad\quad K^{2} = \mathds{1}_{6},\quad\quad \operatorname{tr}K = 0,\)

encoding \(K\partial_{x_{k}} = c^{- 1}\partial_{t_{k}} = \partial_{\tau_{k}}\) and \(K\partial_{\tau_{k}} = \partial_{x_{k}}\). This \(K\) is integrable: its eigendistributions are spanned by coordinate vector fields, so its Nijenhuis tensor vanishes.

\paragraph*{C4 (orthonormal temporal triad).}

\(r_{0} = \frac{1}{\sqrt{3}}(1,1,1),\quad\quad r_{1} = \frac{1}{\sqrt{2}}( - 1,1,0),\quad\quad r_{2} = \frac{1}{\sqrt{6}}( - 1, - 1,2),\)

with \(T = r_{0} \cdot \tau\) and \(y^{a} = r_{a} \cdot \tau\) for \(a = 1,2\). The locked section (the terminology is that of Ref.~\onlinecite{ref7}) is \(\Sigma = \{ y^{1} = y^{2} = 0\}\), that is \(\tau_{k} = T\, r_{0k}\). We write \(\widehat{n} \equiv r_{0}\) when \(r_{0}\) is regarded as a direction in physical space; \(\widehat{n}\) is a \(\delta\)-unit coordinate vector, so \(\widehat{g}\left( \widehat{n},\widehat{n} \right)\) denotes the \(\widehat{g}\)-norm of a fixed background direction, a function on \(\Sigma\). The direction \(\widehat{n}\) is fixed by the choice of the synchronized temporal section of the application, and this is why it reappears as a preferred celestial direction in Sec.~\ref{s5.5}.

\paragraph*{C5 (signature and weak-field conventions).}

Induced metrics on \(\Sigma\) use the mostly-plus convention \(( + , + , + , - )\) with \(T\) timelike. In the weak-field sections the parametrized post-Newtonian (PPN) form in isotropic coordinates is \({\widehat{g}}_{TT} = - (1 - 2U)\), \({\widehat{g}}_{kl} = (1 + 2\gamma U)\delta_{kl}\), with \(U = GM_{\odot}/\left( rc^{2} \right)\).

\paragraph*{C6 (eigenbundles).}

With \(u_{k} = x_{k} + \tau_{k}\) and \(v_{k} = x_{k} - \tau_{k}\), so that \(\partial_{u_{k}} = \frac{1}{2}\left( \partial_{x_{k}} + \partial_{\tau_{k}} \right)\) and \(\partial_{v_{k}} = \frac{1}{2}\left( \partial_{x_{k}} - \partial_{\tau_{k}} \right)\),

\(K\partial_{u_{k}} = + \partial_{u_{k}},\quad\quad K\partial_{v_{k}} = - \partial_{v_{k}},\)

so \(V_{+} = \operatorname{span}\{\partial_{u_{k}}\}\) and \(V_{-} = \operatorname{span}\{\partial_{v_{k}}\}\), each three-dimensional, and

\(h\left( \partial_{u_{k}},\partial_{u_{l}} \right) = \frac{1}{4}\left( \delta_{kl} - \delta_{kl} \right) = 0,\quad\quad h\left( \partial_{u_{k}},\partial_{v_{l}} \right) = \frac{1}{2}\delta_{kl}.\)

We write \(L_{+}\) and \(L_{-}\) for the local leaf spaces of the foliations tangent to \(V_{-}\) and \(V_{+}\) respectively, coordinatized by \(u\) and \(v\); each leaf \(\{ v = \text{const}\}\) of the foliation tangent to \(V_{+}\) is thereby identified with \(L_{+}\).

\paragraph*{C7 (symbols reserved).}

\(\Omega\) is the antisymmetric part of \(\Pi\) in \eqref{e24}; \(\Lambda_{c}\) a conformal factor; \(H_{kl}\) the traceless anisotropic part of the spatial metric in Section~\ref{s5.5}; \(A_{\mu}^{a}\) the graviphoton; \(A,B\) the blocks of an automorphism in Proposition~\ref{r1} and Theorem~\ref{r11}, and \(E = A + B\) the corresponding element of \(\operatorname{GL}\left( 3,\mathbb{R} \right)\); \(m_{\Phi}\) the mass of a bulk scalar; \(M_{\odot}\) the source mass; \(\mathcal{N}\) the Nijenhuis tensor; \(N\) the lapse; \(\mathcal{H}\) the generalized metric.

\subsection{The automorphism group of the flat model}\label{s2.1}
The following proposition is used from Sec.~\ref{s3.5} onwards and is independent of the compatibility condition.

\begin{proposition}\label{r1}
\(\operatorname{Aut}(h,K) \cong \operatorname{GL}\left( 3,\mathbb{R} \right)\).
\end{proposition}

\begin{proof} For \(O = \begin{pmatrix}
A & B \\
C & D
\end{pmatrix}\): \(OK = \begin{pmatrix}
B & A \\
D & C
\end{pmatrix}\) and \(KO = \begin{pmatrix}
C & D \\
A & B
\end{pmatrix}\), so \(\lbrack O,K\rbrack = 0\) iff \(B = C\) and \(A = D\). Imposing \(O^{T}hO = h\) on \(O = \begin{pmatrix}
A & B \\
B & A
\end{pmatrix}\) gives \(A^{T}A - B^{T}B= \mathds{1}\) and \(A^{T}B = B^{T}A\): \(18 - 6 - 3 = 9\) parameters. In the eigenbasis the action is \(u \mapsto Eu\), \(v \mapsto \left( E^{T} \right)^{- 1}v\), with \(E = A + B \in \operatorname{GL}\left( 3,\mathbb{R} \right)\).
\end{proof}

At Lie-algebra level, \(\Lambda^{T}h + h\Lambda = 0\) gives \(\Lambda = \begin{pmatrix}
P & Q \\
Q^{T} & S
\end{pmatrix}\) with \(P,S\) antisymmetric, dimension \(15\); then \(\lbrack\Lambda,K\rbrack = 0\) iff \(Q = Q^{T}\) and \(P = S\), dimension \(6 + 3 = 9\), and \(\{\Lambda,K\} = 0\) iff \(Q = - Q^{T}\) and \(P = - S\), dimension \(3 + 3 = 6\), with \(9 + 6 = 15\).

\section{Compatible metrics: isotropy and neutral signature}\label{s3}
\subsection{The sign of the compatibility condition}\label{s3.1}
\begin{proposition}\label{r3}
The flat form and structure of C2--C3 satisfy \(K^{T}hK = - h\).
\end{proposition}

\begin{proof} \(hK = \begin{pmatrix}
0 & \mathds{1}_{3} \\
 - \mathds{1}_{3} & 0
\end{pmatrix}\), whence \(K^{T}(hK) = \begin{pmatrix}
 - \mathds{1}_{3} & 0 \\
0 & \mathds{1}_{3}
\end{pmatrix} = - h\). Independently, \(h\left( K\partial_{x_{1}},K\partial_{x_{1}} \right) = h\left( \partial_{\tau_{1}},\partial_{\tau_{1}} \right) = - 1 = - h\left( \partial_{x_{1}},\partial_{x_{1}} \right)\).
\end{proof}

The minus sign is the anti-invariance condition that defines a para-Hermitian structure \cite{ref1,ref2,ref12}. The invariant condition \(K^{T}gK = + g\) defines a different class of metrics; Proposition~\ref{r3} shows that the flat background violates it, and Section~\ref{s6} shows independently that it makes every static induced metric with positive-definite spatial part Riemannian. Throughout we use

\begin{equation}
\mathcal{C}:\quad\quad K^{T}gK = - g,
\label{e6}
\end{equation}

and treat the plus sign separately in Section~\ref{s6}.

\subsection{Isotropy and the component count}\label{s3.2}
\begin{lemma}[standard]\label{r4}
For any \(K\) with \(K^{2}= \mathds{1}\) and \(\operatorname{tr}K = 0\): if \(g\) satisfies \(\mathcal{C}\), then \(V_{+}\) and \(V_{-}\) are totally \(g\)-isotropic.
\end{lemma}

\begin{proof} For \(X,Y \in V_{\pm}\) the eigenvalue gives \(g(KX,KY) = ( \pm 1)^{2}g(X,Y) = g(X,Y)\), while \(\mathcal{C}\) gives \(g(KX,KY) = - g(X,Y)\). Hence \(2g(X,Y) = 0\).
\end{proof}

\begin{lemma}\label{r5}
In the eigenbasis, \(K_{B}^{A} = \epsilon_{A}\delta_{B}^{A}\) with \(\epsilon = ( + , + , + , - , - , - )\). Define the compatibility defect 
\begin{equation}
M_{AB} \equiv \left( K^{T}gK + g \right)_{AB} = \left( 1 + \epsilon_{A}\epsilon_{B} \right)g_{AB}\quad\left( \text{no sum} \right).
\label{e7}
\end{equation}
 Then \(\mathcal{C}\) holds if and only if \(M = 0\), if and only if \(g_{+ +} = g_{- -} = 0\): twelve linear conditions on twenty-one components, leaving nine. Writing \(g = \begin{pmatrix}
0 & \Pi \\
\Pi^{T} & 0
\end{pmatrix}\) with \(\Pi\) an arbitrary invertible \(3 \times 3\) matrix, one has \(g^{- 1} = \begin{pmatrix}
0 & \left( \Pi^{T} \right)^{- 1} \\
\Pi^{- 1} & 0
\end{pmatrix}\).
\end{lemma}

\begin{proof} In the eigenbasis \((K^{T}gK)_{AB}=\epsilon_{A}\epsilon_{B}\,g_{AB}\), so \(M_{AB}=(1+\epsilon_{A}\epsilon_{B})g_{AB}\); the factor \(1 + \epsilon_{A}\epsilon_{B}\) equals \(2\) within a single eigenbundle and \(0\) across bundles. The blocks \(g_{+ +}\) and \(g_{- -}\) are symmetric \(3 \times 3\), six components each; \(21 - 12 = 9\). The inverse is verified by \(gg^{- 1} = \operatorname{diag}\left( \Pi\Pi^{- 1},\Pi^{T}\left( \Pi^{T} \right)^{- 1} \right) = \mathds{1}_{6}\).
\end{proof}

Note for repeated later use that \(M\) lies in \(\operatorname{Sym}^{2}V_{+}^{*} \oplus \operatorname{Sym}^{2}V_{-}^{*}\) and is block-diagonal, while \(g^{- 1}\) is block-off-diagonal. Equivalently, a para-Hermitian metric is a nondegenerate pairing \(\langle \cdot , \cdot \rangle:V_{+} \times V_{-}\rightarrow\mathbb{R}\), which is \(n^{2} = 9\) functions for \(n = 3\), and the eigendistributions are Lagrangian \cite{ref1,ref2}.

\subsection{Neutral signature}\label{s3.3}
\begin{theorem}\label{r6}
Let \(\dim\mathcal{M} =2n\) and let \(g\) satisfy \(\mathcal{C}\). Then \(g\) has signature \((n,n)\).
\end{theorem}

\begin{proof} By Lemma~\ref{r4} both \(V_{\pm}\) are isotropic \(n\)-planes, and since \(g\) is nondegenerate on \(T\mathcal{M} =V_{+} \oplus V_{-}\), the pairing \(V_{+} \times V_{-}\rightarrow\mathbb{R}\) is nondegenerate. Choose a basis \(\{ e_{i}\}\) of \(V_{+}\) and the \(g\)-dual basis \(\{ f_{j}\}\) of \(V_{-}\), so that

\(g\left( e_{i},e_{j} \right) = 0,\quad\quad g\left( f_{i},f_{j} \right) = 0,\quad\quad g\left( e_{i},f_{j} \right) = \delta_{ij}.\)

Set \(w_{i}^{\pm} = \left( e_{i} \pm f_{i} \right)/\sqrt{2}\). Then

\[\begin{matrix}
g\left( w_{i}^{\pm},w_{j}^{\pm} \right) & = \frac{1}{2}\left( 0 \pm \delta_{ij} \pm \delta_{ji} + 0 \right) = \pm \delta_{ij}, \\
g\left( w_{i}^{+},w_{j}^{-} \right) & = \frac{1}{2}\left( g\left( e_{i},e_{j} \right) - g\left( e_{i},f_{j} \right) + g\left( f_{i},e_{j} \right) - g\left( f_{i},f_{j} \right) \right) = \frac{1}{2}\left( - \delta_{ij} + \delta_{ji} \right) = 0.
\end{matrix}\]

The \(2n\) vectors \(w_{i}^{\pm}\) form a \(g\)-orthogonal basis with \(n\) positive and \(n\) negative norms, independent because \(\{ e_{i},f_{j}\}\) are.
\end{proof}

\begin{corollary}\label{r7}
A para-Hermitian metric is Lorentzian only if \(n = 1\), that is \(\dim\mathcal{M} =2\). In four dimensions every compatible metric has signature \((2,2)\).
\end{corollary}

\begin{proof}[Second proof, basis-free]

The maximal dimension of a totally isotropic subspace of a real quadratic form of signature \((p,q)\) is its Witt index \(\min(p,q)\) \cite{refLam}. A Lorentzian metric in \(2n\) dimensions has signature \((1,2n - 1)\) or \((2n - 1,1)\), hence Witt index one, so its totally isotropic subspaces are at most one-dimensional. Lemma~\ref{r4} demands an isotropic \(n\)-plane, so \(n \leq 1\).
\end{proof}

\emph{Remark} (the obstruction is specific to anti-invariance under \(K^{2}= + \mathds{1}\)). For a complex structure \(J\) with \(J^{2}= - \mathds{1}\) and the invariance condition \(g(J \cdot ,J \cdot ) = + g\), the eigendistributions live in the complexified tangent bundle, and Hermitian metrics exist in every even signature \((2p,2q)\). The obstruction below arises from anti-invariance under a structure squaring to \(+ \mathds{1}\), which is what makes the real eigendistributions isotropic. The Witt index is also the invariant measuring how much multi-time content a signature carries: it equals one for \((3,1)\) and for \((1,3)\) alike, these differing only by an overall sign of the metric, so genuine multi-time behaviour requires \(\min(p,q) \geq 2\), which within the para-Hermitian family \((n,n)\) means \(n \geq 2\).

\begin{corollary}[rigidity of the null cone in the bulk]\label{r8}
For every compatible metric, at every point, the null cone contains the two fixed \(n\)-planes \(V_{\pm}\), specified by \(K\) alone and independent of \(g\), hence of any matter distribution \cite{ref11}.
\end{corollary}

A compatible metric therefore carries a conformal structure pinned to a fixed background frame at every point. In a theory in which \(g\) is the gravitational field, these null directions are the same for every gravitational field.
\section{Sections of a para-Hermitian manifold: the dimensional dichotomy}\label{s3.4}
\subsection{Fixed null directions on a section of dimension exceeding \(n\)}\label{s3.4a}
\begin{theorem}[fixed null rays]\label{r9}
Let \(\Sigma\) be a \(D\)-dimensional submanifold of a \(2n\)-dimensional para-Hermitian manifold, and let \(g\) be any compatible metric. Then:

\begin{enumerate}
\def\labelenumi{(\roman{enumi})}
\item
  At every point, \(\dim\left( V_{\pm} \cap T\Sigma \right) \geq D - n\). Every vector in these intersections is \(g\)-null, for every compatible \(g\). The intersections are determined by \(K\) and \(\Sigma\) alone and are independent of \(g\), hence of the matter distribution. In particular the obstruction is non-vacuous when \(D > n\).
\item
  For \(2n = 6\) and the linear section \(\Sigma = \{\tau_{k} = T{\widehat{n}}_{k}\}\) with \(D = 4\), the intersections are one-dimensional and spanned by the constant vector fields 
\begin{equation}
\ell_{\pm} = \partial_{T} \pm {\widehat{n}}^{k}\partial_{x_{k}}.
\label{e11}
\end{equation}

\end{enumerate}
\end{theorem}

The theorem is independent of any field equations: a section of dimension exceeding \(n\) meets both eigendistributions in nonzero vectors.

\begin{proof} (i) For subspaces of a \(2n\)-dimensional space, \(\dim\left( V_{\pm} \cap T\Sigma \right) \geq \dim V_{\pm} + \dim T\Sigma - 2n = n + D - 2n = D - n\). Any vector in the intersection is \(g\)-null by Lemma~\ref{r4}, for every compatible \(g\). Here \(V_{\pm}\) is fixed by \(K\) and \(T\Sigma\) by \(\Sigma\), both independently of \(g\).

(ii) On \(\Sigma\) we have \(\partial_{T} = {\widehat{n}}^{k}\partial_{\tau_{k}}\), so \(\ell_{+} = {\widehat{n}}^{k}\left( \partial_{x_{k}} + \partial_{\tau_{k}} \right) = 2{\widehat{n}}^{k}\partial_{u_{k}} \in V_{+}\) and \(\ell_{-} = - {\widehat{n}}^{k}\left( \partial_{x_{k}} - \partial_{\tau_{k}} \right) = - 2{\widehat{n}}^{k}\partial_{v_{k}} \in V_{-}\), the overall sign of \(\ell_{-}\) being a normalization. Both are tangent to \(\Sigma\), and \(D - n = 1\), so these span the intersections.
\end{proof}

Part~(i) applies to every section. A non-flat section \(\tau_{k} = T{\widehat{n}}_{k} + \xi_{k}(x)\) modifies \({\widehat{g}}_{kl}\), and the counting still yields a \(g\)-independent null direction field on \(\Sigma\) whenever \(D > n\); linearity only makes that direction constant. Section~\ref{s3.6} shows that for \(D \leq n\) a suitable section avoids the obstruction, so \(D > n\) is exactly the condition under which it is unavoidable.

\subsection{The escape condition and the double-field-theory escape}\label{s3.6}
Theorem~\ref{r9} shows that the obstruction is present when \(D > n\). We now show that at \(D \leq n\) it disappears completely, provided the section is transverse to both eigendistributions.

\begin{theorem}[unconstrained transverse sections]\label{r12}
Let \(\Sigma\) be a \(D\)-dimensional submanifold of a \(2n\)-dimensional almost para-Hermitian manifold, transverse to \(V_{+}\) and \(V_{-}\). Then \(D \leq n\), and \(T\Sigma\) is the graph of an injective bundle map \(\varphi:W \rightarrow V_{-}\) for some \(D\)-dimensional \(W \subseteq V_{+}\). With \(\langle \cdot , \cdot \rangle\) the perfect pairing \(V_{+} \times V_{-}\rightarrow\mathbb{R}\) induced by \(g\), 
\begin{equation}
g|_{\Sigma}(e + \varphi e,\mspace{6mu} f + \varphi f) = \langle e,\varphi f\rangle + \langle f,\varphi e\rangle,\quad\quad e,f \in W.
\label{e21}
\end{equation}
 For fixed \(\Sigma\), every nondegenerate symmetric bilinear form on \(T\Sigma\) arises in this way at a given point from some compatible \(g\); for fixed \(g\), every such form arises from some injective \(\varphi\). The induced metric on a transverse section is therefore unconstrained by compatibility, and in particular may be Lorentzian.
\end{theorem}

\begin{proof} Transversality to \(V_{-}\) makes the projection along \(V_{-}\) onto \(V_{+}\) injective on \(T\Sigma\), so \(T\Sigma\) is the graph of a linear map \(\varphi\) from its image \(W\), of dimension \(D \leq \dim V_{+} = n\), to \(V_{-}\). Transversality to \(V_{+}\) makes \(\varphi\) injective, since \(\ker\varphi = T\Sigma \cap V_{+}\). In \eqref{e21} the \(V_{+}V_{+}\) and \(V_{-}V_{-}\) terms vanish by Lemma~\ref{r4}, leaving the symmetrization of \(\beta(e,f) = \langle e,\varphi f\rangle\). Let \(S\) be a nondegenerate symmetric bilinear form on \(W\); it suffices to achieve \(\beta = \frac{1}{2}S\). For fixed \(\varphi\), extend a basis \(\left( e_{i} \right)_{i \leq D}\) of \(W\) to a basis of \(V_{+}\) and \(\left( \varphi e_{i} \right)_{i \leq D}\) to a basis of \(V_{-}\), and define the pairing in these bases by the invertible block matrix \(\operatorname{diag}\left( \frac{1}{2}S\left( e_{i},e_{j} \right),\mathds{1}_{n - D} \right)\); every perfect pairing defines a compatible metric (Lemma~\ref{r5}). For fixed \(g\), extend each functional \(\frac{1}{2}S( \cdot ,f)\) on \(W\) to \(V_{+}\), by zero on a fixed complement of \(W\), and let \(\varphi f \in V_{-}\) represent it through the perfect pairing; \(\varphi\) is linear, and injective because \(S\) is nondegenerate.
\end{proof}

The statement is pointwise. For \(D = n\) it holds globally along \(\Sigma\): given any metric \(\widehat{g}\) on \(\Sigma\), the formula \(\langle e,\varphi f\rangle = \frac{1}{2}\widehat{g}(e + \varphi e,f + \varphi f)\), with \(\varphi:V_{+} \rightarrow V_{-}\) invertible, defines a perfect pairing along \(\Sigma\); this pairing extends to a perfect pairing, hence to a compatible metric, on a neighbourhood of \(\Sigma\), and that metric induces \(\widehat{g}\). For \(D < n\) the same construction applies locally.

\begin{corollary}\label{r13}
A tangent vector is null for every compatible \(g\) if and only if it lies in \(V_{+} \cup V_{-}\); hence a section is free of \(g\)-independent null directions if and only if it is transverse to both eigendistributions. A four-dimensional Lorentzian section free of \(g\)-independent null directions therefore requires \(n \geq 4\), that is a bulk of dimension at least eight, of signature \((4,4)\) in the minimal case. For \(n = 3\) every four-dimensional submanifold carries at least one \(g\)-independent null direction in each eigendistribution; this is the obstruction analysed in Secs.~\ref{s4} and \ref{s5}.
\end{corollary}

\begin{proof} Write \(X = X_{+} + X_{-}\) with \(X_{\pm} \in V_{\pm}\). By Lemma~\ref{r4}, \(g(X,X) = 2\langle X_{+},X_{-}\rangle\), and the pairing of a compatible metric is an arbitrary perfect pairing (Lemma~\ref{r5}); hence \(X\) is null for every compatible \(g\) exactly when \(X_{+} = 0\) or \(X_{-} = 0\), that is when \(X \in V_{+} \cup V_{-}\). The first statement follows. The second is its restatement for \(T\Sigma\), which meets \(V_{+} \cup V_{-}\) only in zero exactly when it is transverse to both eigendistributions, and Theorem~\ref{r12} then gives \(D \leq n\) together with an unconstrained induced metric; for \(D = 4\) this means \(n \geq 4\). For \(n = 3\), Theorem~\ref{r9} gives \(\dim\left( T\Sigma \cap V_{\pm} \right) \geq 1\).
\end{proof}

\begin{remark}[\(n = 3\) is the unique obstructed case for a four-dimensional section]\label{r14}
Theorem~\ref{r9} and Corollary~\ref{r13} together classify the para-Hermitian signatures \((n,n)\) according to the fate of a four-dimensional section. For \(n \leq 2\) the bulk has dimension at most four; for \(n = 2\) a four-dimensional section is an open subset of the bulk, of signature \((2,2)\) by Corollary~\ref{r7}. For \(n \geq 4\) one has \(D = 4 \leq n\), and the transverse escape of Theorem~\ref{r12} is available at the cost of a bulk of dimension at least eight. For \(n = 3\) a four-dimensional section is a proper submanifold with \(D = 4 > 3 = n\), hence obstructed; the signature \((3,3)\) of Ref.~\onlinecite{ref7} is therefore the unique one in which the question of this section is both non-vacuous and unavoidable. The obstruction applies equally in other dimensions: for \((2,2)\), for instance, a three-dimensional section has \(D = 3 > 2 = n\) and inherits a fixed null direction in each eigendistribution by the same counting.
\end{remark}

\begin{remark}[general covariance is restored on the escaping sections]\label{r15}
Section~\ref{s4} shows that \(K\) is an absolute object and that the residual gauge group of the bulk is \(\operatorname{Diff}\left( L_{+} \right) \times \operatorname{Diff}\left( L_{-} \right)\). The escaping sections recover substantive general covariance, as follows. Let \(K\) be integrable and take \(D = n\), so that, locally, \(\Sigma\) is a graph \(\{(u,\varphi u)\}\) with \(\varphi:L_{+} \rightarrow L_{-}\) a diffeomorphism. A \(K\)-preserving diffeomorphism acts as \(u \mapsto U(u)\), \(v \mapsto V(v)\) by Proposition~\ref{r16} (see below), and maps \(\Sigma\) to the graph of \(V \circ \varphi \circ U^{- 1}\); it preserves \(\Sigma\) when \(V = \varphi \circ U \circ \varphi^{- 1}\), which for invertible \(\varphi\) determines \(V\) from any \(U\). The stabilizer of \(\Sigma\) is therefore, locally, isomorphic to \(\operatorname{Diff}\left( L_{+} \right)\), and its induced action on \(\Sigma\), coordinatized by \(u\), is \(U\) itself: the full diffeomorphism group of the section. The same holds for a maximally isotropic leaf \(\Sigma = \{ v = v_{0}\}\), on which \(\operatorname{Diff}\left( L_{+} \right)\) acts as \(\operatorname{Diff}(\Sigma)\) directly. Both escapes thus restore substantive general covariance on the section, and they differ only in whether the induced metric carries information: identically zero in the maximally isotropic case, completely unconstrained in the transverse case. For \(D < n\) the section is a graph over a \(D\)-dimensional submanifold of \(L_{+}\), and we leave this case open.
\end{remark}

There are two distinct escapes, and the second is the one operative in double field theory.

The first is Theorem~\ref{r12}: a transverse section of dimension at most \(n\), whose induced metric is unconstrained, at the price that the bulk must be at least twice the spacetime dimension. For a four-dimensional section this requires \(n \geq 4\), that is a bulk of dimension at least eight, with signature \((4,4)\) in the minimal case; the construction of Ref.~\onlinecite{ref7} has \(n = 3\), one unit below that bound.

The second is of a different kind and concerns which object carries the physical metric. In double field theory the physical section is maximally isotropic, typically a leaf of the foliation tangent to \(V_{+}\), so that \(T\Sigma = V_{+}|_{\Sigma}\) and the restriction of the neutral metric \(\eta\) to \(\Sigma\) vanishes identically. The physical spacetime metric is read off the generalized metric \(\mathcal{H}\), a second, positive-definite structure, independent of the para-Hermitian condition \cite{ref3,ref4,ref5,ref6}. Double field theory escapes the obstruction because the constrained object \(\eta\) and the physical metric \(\mathcal{H}\) are different objects. The same observation reappears as escape~(e) of Section~\ref{s7.4}, the route to soft enforcement that survives among those considered there.

Both escapes lead to the same conclusion: if the para-Hermitian condition constrains the metric that light and matter see, on a section of dimension exceeding half the bulk dimension, that metric has null directions fixed independently of \(g\). The construction of Ref.~\onlinecite{ref7}, with \(\dim\Sigma = 4 > 3 = n\) and \(g\) itself as the physical metric, lies in this case.
\section{\texorpdfstring{\(K\)}{K}-preserving diffeomorphisms and the stabilizer of the linear section}\label{s4}
\subsection{Loss of general covariance}\label{s4a}
If \(K\) is fixed background structure and \(g\) is dynamical, then under a diffeomorphism \(\phi\) one has \(g \mapsto \phi^{*}g\) with \(K\) unchanged \cite{ref16,ref17}, and the constraint surface \(\{ g:K^{T}gK = - g\}\) is mapped to itself precisely when \(\phi\) preserves \(K\) up to sign, by Corollary~\ref{r13}.

\begin{proposition}[standard for bi-Lagrangian foliations, \cite{ref2}]\label{r16}
Let \(K\) be integrable, so that adapted eigencoordinates exist in which \(K_{B}^{A} = \epsilon_{A}\delta_{B}^{A}\) is constant; this holds for the \(K\) of C3. A vector field satisfies \(\mathcal{L}_{\xi}K = 0\) if and only if, in those coordinates, \(\xi^{u_{k}} = \xi^{u_{k}}(u)\) and \(\xi^{v_{k}} = \xi^{v_{k}}(v)\).
\end{proposition}

\begin{proof} For constant \(K_{B}^{A} = \epsilon_{A}\delta_{B}^{A}\),

\[\left( \mathcal{L}_{\xi}K \right)_{B}^{A} = \xi^{C}\partial_{C}K_{B}^{A} - K_{B}^{C}\partial_{C}\xi^{A} + K_{C}^{A}\partial_{B}\xi^{C} = \left( \epsilon_{A} - \epsilon_{B} \right)\,\partial_{B}\xi^{A},\]

which vanishes automatically for \(\epsilon_{A} = \epsilon_{B}\) and requires \(\partial_{B}\xi^{A} = 0\) for \(\epsilon_{A} \neq \epsilon_{B}\). The computation uses adapted coordinates, which exist when \(K\) is integrable.
\end{proof}

Hence the residual gauge group is

\[\mathcal{G} = \operatorname{Diff}\left( L_{+} \right) \times \operatorname{Diff}\left( L_{-} \right),\]

three functions of \(u\) and three of \(v\), acting on fields of all six variables. Harmonic gauge and the constraint algebra of general relativity both require the full \(\operatorname{Diff}\left( \mathcal{M} \right)\). The gauge group of a theory with the constraint \(\mathcal{C}\) is \(\mathcal{G}\), and the transformations it induces on \(\Sigma\) are generated by functions of three variables; the defining invariance of Einstein gravity is generated by four functions of four variables.

\emph{Remark} (relation to the absolute-object literature). In substance this is the statement that \(K\) is an \emph{absolute object} in the sense of Anderson \cite{ref18,ref19}: a field that acts on the dynamical variables and is itself fixed, whose presence reduces substantive general covariance to the automorphisms of that field. That diagnosis is standard. What is specific here is the computation of the residual group as \(\operatorname{Diff}\left( L_{+} \right) \times \operatorname{Diff}\left( L_{-} \right)\), the fact that in this case the absolute object constrains the causal structure directly (Corollary~\ref{r10}), and the identification in Remark~\ref{r15} of the sections on which substantive covariance survives.

There is one escape: promote \(K\) to a dynamical field, so that \(\phi\) acts on \((g,K)\) and \(\mathcal{C}\) becomes covariant. \(\mathcal{C}\) must then be enforced by the action. In Ref.~\onlinecite{ref7} the action contains \(R\lbrack g\rbrack\), a rapidity kinetic term and a potential, all independent of \(K\), so variation with respect to \(K\) is trivial and \(\mathcal{C}\) is left to be imposed by hand (see also Ref.~\onlinecite{refCorr}, item~6). Enforcement by a potential is the subject of Section~\ref{s7}.

\emph{Remark} (consequence used below). Because the gauge group is reduced to \(\mathcal{G}\), \(T\) and \(\widehat{n}\) are physically distinguished. Terms such as ``static'' and ``isotropic'' are conditions on the solution, and every coordinate change used below lies in \(\mathcal{G}\).
\subsection{The stabilizer of the linear section in \texorpdfstring{\(\operatorname{Aut}(h,K)\)}{Aut(h,K)}}\label{s3.5}
\begin{theorem}[residual little group of the flat background]\label{r11}
The identity component of the subgroup of \(\operatorname{Aut}(h,K)\) preserving the linear section \(\Sigma\) is \(SO(2)_{\widehat{n}} \times SO(1,1)_{\widehat{n}},\) two parameters: spatial rotations about \(\widehat{n}\) and boosts along \(\widehat{n}\). This is the stabilizer in \(SO(3,1)\) of the pair of null rays spanned by \(\ell_{\pm}\). The full stabilizer of \(\Sigma\) contains in addition discrete elements: the transpositions of the permutation group \(S_{3}\) acting on the coordinate index \(k\), realized by \(A = P\) a permutation matrix with \(B = 0\) (the three-cycles lie in \(SO(2)_{\widehat{n}}\)); and elements with \(Ar_{0} = - r_{0}\), which act on \(\Sigma\) as \(T \mapsto - T\) composed with a spatial map.
\end{theorem}

\begin{proof} By Proposition~\ref{r1}, every element of \(\operatorname{Aut}(h,K)\) has the form \(O = \begin{pmatrix}
A & B \\
B & A
\end{pmatrix}\) with \(A^{T}A - B^{T}B= \mathds{1}\) and \(A^{T}B = B^{T}A\), acting as \(x' = Ax + B\tau\) and \(\tau' = Bx + A\tau\). Preservation of \(\Sigma = \{\tau \parallel r_{0}\}\) requires \(\tau' \parallel r_{0}\) for all \(x\) and all \(T\), hence

\[Bx \in \operatorname{span}\left( r_{0} \right)\ \forall x\  \Rightarrow \ B = r_{0}b^{T}\ \left( \text{rank} \leq 1 \right),\quad\quad Ar_{0} = \mu r_{0}.\]

Write \(w = A^{T}r_{0}\). Then \(B^{T}B = bb^{T}\) and \(A^{T}A= \mathds{1} +bb^{T}\), while \(A^{T}B = wb^{T}\) and \(B^{T}A = bw^{T}\); symmetry of \(A^{T}B\) forces \(w \parallel b\). Applying \(A^{T}A\) to \(r_{0}\) gives \(\mu w = r_{0} + \left( b \cdot r_{0} \right)b\), which with \(w \parallel b\) requires either \(b = 0\) or \(b \parallel r_{0}\).

\emph{Rotations.} \(b = 0\): then \(A^{T}A= \mathds{1}\), so \(A \in O(3)\) with \(Ar_{0} = \mu r_{0}\), \(|\mu| = 1\). The identity component is \(SO(2)_{\widehat{n}}\), acting on \(\Sigma\) as a spatial rotation about \(\widehat{n}\) with \(T' = T\); the components with \(\mu = - 1\) act as \(T' = - T\).

\emph{Boosts.} \(b = \sigma r_{0}\): with \(P = r_{0}r_{0}^{T}\), \(A= \mathds{1} +(c - 1)P\), \(B = \sigma P\), one has \(A^{T}A - B^{T}B= \mathds{1} +\left( c^{2} - \sigma^{2} - 1 \right)P\), equal to \(\mathds{1}\) iff \(c^{2} - \sigma^{2} = 1\), and \(A^{T}B = c\sigma P\) is symmetric. Setting \(c = \cosh\vartheta\), \(\sigma = \sinh\vartheta\),

\begin{equation}
x' = x + \left( \cosh\vartheta - 1 \right)\left( \widehat{n} \cdot x \right)\widehat{n} + \sinh\vartheta\, T\widehat{n},\quad\quad T' = \cosh\vartheta\, T + \sinh\vartheta\,\left( \widehat{n} \cdot x \right).
\label{e17}
\end{equation}

The general element with \(b \parallel r_{0}\) is the product of such a boost with an element of \(\operatorname{Stab}\left( \pm r_{0} \right) \subset O(3)\), since \(A^{T}A= \mathds{1} +\sigma^{2}P\) gives \(A = R\left\lbrack \mathds{1} +\left( \sqrt{1 + \sigma^{2}} - 1 \right)P \right\rbrack\) with \(Rr_{0} = \pm r_{0}\); the two displayed families therefore generate the stabilizer.

\emph{Obstruction for a transverse boost.} A boost along \(e_{1}\) would need \(B = \sinh\vartheta\, e_{1}e_{1}^{T}\), whence \(\tau' = \sinh\vartheta\, x_{1}e_{1} + T\, Ar_{0}\). The first term points along \((1,0,0)\), whereas \(\Sigma\) requires it along \(r_{0} \propto (1,1,1)\); its \(r_{0}\)-projection is \(\frac{1}{3}x_{1}(1,1,1) \neq x_{1}(1,0,0)\).

\emph{Discrete elements.} For \(A = P\) a permutation matrix and \(B = 0\) one has \(P^{T}P= \mathds{1}\) and \(Pr_{0} = r_{0}\), so all of \(S_{3}\) preserves \(\Sigma\). The three-cycles have \(\det P = + 1\) and are rotations by \(\pm 120^{\circ}\) about \(\widehat{n}\), hence lie in \(SO(2)_{\widehat{n}}\). A transposition has eigenvalues \(( + 1, + 1, - 1)\) and is therefore a reflection whose mirror plane \emph{contains} \(\widehat{n}\); it lies in the component of \(\operatorname{Stab}\left( r_{0} \right) \cong O(2)\) with determinant \(- 1\).

Finally \(SO(2) \times SO(1,1)\) is the stabilizer of two independent null rays in \(SO(3,1)\): under \eqref{e17} one computes \(\ell_{+} \mapsto e^{+ \vartheta}\ell_{+}\) and \(\ell_{-} \mapsto e^{- \vartheta}\ell_{-}\), so the boost rescales \(\ell_{\pm}\) by reciprocal factors \(e^{\pm \vartheta}\), mapping each ray to itself.
\end{proof}

\emph{Remark}. Theorem~\ref{r11} characterizes the symmetry of the flat compatible background \((h,K)\) \cite{ref16,ref17}, since \(\operatorname{Aut}(h,K)\) is the automorphism group of the pair \((h,K)\). For a general compatible metric the invariant statements are Theorem~\ref{r9} and Corollary~\ref{r10}, which hold pointwise for every \(g\). The content of Theorem~\ref{r11} is that the symmetry group of the vacuum itself, before any dynamics, is the two-parameter little group of the null rays \(\ell_{\pm}\).

\section{Induced metrics on the linear six-to-four section}\label{s5}
\subsection{Causal rigidity}\label{s5.0}
\begin{corollary}[causal rigidity]\label{r10}
On the linear \(6 \rightarrow 4\) section, for every compatible metric:

\begin{enumerate}
\def\labelenumi{(\roman{enumi})}
\item
  The induced metric satisfies the two solution-independent identities 
\begin{equation}
\text{(a)}\quad{\widehat{g}}_{TT} = - \,{\widehat{g}}_{kl}\,{\widehat{n}}^{k}{\widehat{n}}^{l},\quad\quad\quad\quad\text{(b)}\quad{\widehat{g}}_{kT}\,{\widehat{n}}^{k} = 0.
\label{e12}
\end{equation}
 These identities hold for every compatible metric.
\item
  The metric induced on the two-plane spanned by \(\partial_{T}\) and \(\widehat{n} \cdot \partial_{x}\) is \(\widehat{g}\left( \widehat{n},\widehat{n} \right)\left( dl^{2} - dT^{2} \right)\), with \(l = \widehat{n} \cdot x\), conformally flat in two dimensions, so the coordinate speed of light along \(\pm \widehat{n}\) is unity wherever \(\widehat{g}\left( \widehat{n},\widehat{n} \right) \neq 0\), for every matter distribution.
\item
  Consequently, for a point \(p = (x_{p},T_{p})\) of \(\Sigma\) and \(L > 0\), the point \(q = (x_{p} + L\widehat{n},\,T_{p} + L)\) lies in \(J^{+}(p)\), and the first light signal from \(p\) reaches the spatial position \(x_{p} + L\widehat{n}\) at coordinate time at most \(T_{p} + L\). If the integral curve of \(\ell_{+}\) from \(p\) to \(q\) is not a null pregeodesic, then \(p\) and \(q\) are timelike related \cite{refONeill} and the arrival is strictly earlier.
\item
  For a static configuration, in which \({\widehat{g}}_{kT} = 0\), the coordinate light speed in a \(\delta\)-unit direction \(\widehat{m}\) is 
\begin{equation}
v\left( \widehat{m} \right)^{2} = \frac{\widehat{g}\left( \widehat{n},\widehat{n} \right)}{\widehat{g}\left( \widehat{m},\widehat{m} \right)},\quad\quad v\left( \widehat{n} \right) \equiv 1.
\label{e13}
\end{equation}
 Hence one of the following holds. Either \(v \equiv 1\), in which case \({\widehat{g}}_{kl} = c(x)\delta_{kl}\) and the four-metric \(\widehat{g} = c(x)\left( dx^{2} - dT^{2} \right)\) is conformally flat, so light propagates on straight coordinate lines at unit coordinate speed in every direction; or \(v\) is direction-dependent, in which case the light cone is anisotropic about the fixed celestial axis \(\widehat{n}\).
\end{enumerate}
\end{corollary}

\begin{proof} (i) From \(\ell_{\pm} = \partial_{T} \pm {\widehat{n}}^{k}\partial_{x_{k}}\) and \(\widehat{g}\left( \ell_{\pm},\ell_{\pm} \right) = 0\), which holds by Theorem~\ref{r9} and Lemma~\ref{r4},

\[0 = \widehat{g}\left( \ell_{\pm},\ell_{\pm} \right) = {\widehat{g}}_{TT} \pm 2{\widehat{n}}^{k}{\widehat{g}}_{kT} + {\widehat{n}}^{k}{\widehat{n}}^{l}{\widehat{g}}_{kl};\]

the sum of the two equations gives \eqref{e12}(a) and the difference gives \eqref{e12}(b).

(ii) In the two-plane, the mixed component is \({\widehat{n}}^{k}{\widehat{g}}_{kT} = 0\) by \eqref{e12}(b), the spatial component is \(\widehat{g}\left( \widehat{n},\widehat{n} \right)\), and the temporal component is \({\widehat{g}}_{TT} = - \widehat{g}\left( \widehat{n},\widehat{n} \right)\) by \eqref{e12}(a); the induced form is therefore \(\widehat{g}\left( \widehat{n},\widehat{n} \right)\left( dl^{2} - dT^{2} \right)\).

(iii) The curve \(\lambda \mapsto \left( x_{p} + \lambda\widehat{n},\mspace{6mu} T_{p} + \lambda \right)\), \(0 \leq \lambda \leq L\), is an integral curve of \(\ell_{+}\), hence causal, so \(q \in J^{+}(p)\); the first arrival lies on \(\partial J^{+}(p)\), generated by null geodesics, hence at coordinate time at most \(T_{p} + L\). A causal curve that is not a null pregeodesic can be deformed to a timelike curve with the same endpoints \cite{refONeill}.

(iv) With \({\widehat{g}}_{kT} = 0\) the null condition for \(dx = v\widehat{m}\, dT\) reads \(v^{2}\widehat{g}\left( \widehat{m},\widehat{m} \right) = - {\widehat{g}}_{TT} = \widehat{g}\left( \widehat{n},\widehat{n} \right)\) by \eqref{e12}(a); this is \eqref{e13}, and \(v\left( \widehat{n} \right) = 1\) identically. If \(v \equiv 1\) then \(\widehat{g}\left( \widehat{m},\widehat{m} \right)\) takes the same value for every \(\delta\)-unit \(\widehat{m}\), so the quadratic form \({\widehat{g}}_{kl}\) is constant on the unit sphere and therefore \({\widehat{g}}_{kl} = c(x)\delta_{kl}\); then \({\widehat{g}}_{TT} = - c\) and \(\widehat{g} = c\left( dx^{2} - dT^{2} \right)\).
\end{proof}

In part~(iv), isotropy of the spatial metric is \emph{derived} in the first branch from isotropy of light propagation, which is an observational input. The first branch is quantified in Section~\ref{s5.4} and the second in Section~\ref{s5.5}, where both are compared with solar-system data. Staticity enters only in part~(iv); \({\widehat{g}}_{kT} = 0\) is supplied by \(T\)-reversal invariance as in Section~\ref{s6}, of which \eqref{e12}(b) already provides the \(\widehat{n}\) component for free.

Because the gauge group is reduced to \(\mathcal{G}\) (Section~\ref{s4}), the coordinates in which these statements are made are physically distinguished: the direction \(\widehat{n}\) is fixed by \(K\), and asymptotic flatness fixes the residual freedom in \(\operatorname{Diff}\left( L_{+} \right) \times \operatorname{Diff}\left( L_{-} \right)\) and identifies coordinate with proper intervals in the asymptotic region.

\subsection{The general compatible metric}\label{s5.1}
By Lemma~\ref{r5} the line element is \(ds^{2} = 2\Pi_{kl}\, du_{k}\, dv_{l}\). Substituting \(du_{k} = dx_{k} + d\tau_{k}\), \(dv_{l} = dx_{l} - d\tau_{l}\), and defining \(S \equiv \Pi + \Pi^{T}\) (symmetric, six components) and \(\Omega \equiv \frac{1}{2}\left( \Pi - \Pi^{T} \right)\) (antisymmetric, three),

\begin{equation}
ds^{2} = S_{kl}\, dx_{k}dx_{l} - 4\Omega_{kl}\, dx_{k}d\tau_{l} - S_{kl}\, d\tau_{k}d\tau_{l}.
\label{e24}
\end{equation}

Nine functions, as required. Check: \(\Pi = \frac{1}{2}\mathds{1}\) gives \(S= \mathds{1}\), \(\Omega = 0\), \(ds^{2} = dx^{2} - d\tau^{2} = h\).

The structural feature is that the temporal block is minus the spatial block, thus the same matrix \(S\). Restricting to \(\Sigma\), where \(d\tau_{k} = r_{0k}dT\),

\begin{equation}
{\widehat{g}}_{kl} = S_{kl},\quad\quad{\widehat{g}}_{kT} = - 2\left( \Omega r_{0} \right)_{k},\quad\quad{\widehat{g}}_{TT} = - \, r_{0}^{T}Sr_{0}.
\label{e25}
\end{equation}

Consistency with Corollary~\ref{r10}(i): \({\widehat{n}}^{k}{\widehat{g}}_{kT} = - 2r_{0}^{T}\left( \Omega r_{0} \right) = 0\) for antisymmetric \(\Omega\), and \({\widehat{g}}_{TT} + r_{0}^{T}Sr_{0} = 0\).

\subsection{The null conditions}\label{s5.2}
\begin{theorem}\label{r17}
The two identities \eqref{e12} of Corollary~\ref{r10}(i) are two conditions on the ten components of the induced metric, reducing it to eight free functions.
\end{theorem}

\begin{proof} The identities are one scalar condition and one component of a covector condition, hence two independent conditions on the ten components of \(\widehat{g}\). The direct count agrees: by \eqref{e25} the induced metric is parametrized by the six components of \(S\) and the two independent components of \(\Omega r_{0}\) orthogonal to \(r_{0}\), subject only to the open condition that \(\Pi = \frac{1}{2}S + \Omega\) be invertible.
\end{proof}

\begin{corollary}[timelike \(T\)-translation; ADM form]\label{r18}
Let \(g\) be compatible and \(\widehat{g}\) the metric induced on the linear section. Then:

\begin{enumerate}
\def\labelenumi{(\roman{enumi})}
\item
  Identity \eqref{e12}(a) reads \({\widehat{g}}_{TT} = - \widehat{g}\left( \widehat{n},\widehat{n} \right)\), so the \(T\)-translation \(\partial_{T}\) is timelike at those points where the spatial metric is positive along the fixed direction \(\widehat{n}\), and null where \(\widehat{g}\left( \widehat{n},\widehat{n} \right) = 0\). Wherever \({\widehat{g}}_{kl}\) is positive definite, \(\partial_{T}\) is timelike. Every ergosurface and every Killing horizon of the \(T\)-translation therefore lies in the locus \(\widehat{g}\left( \widehat{n},\widehat{n} \right) = 0\). The argument uses \eqref{e12}(a) alone.
\item
  Equivalently, in ADM variables with \(N^{k} = \left( {\widehat{g}}_{(3)}^{- 1} \right)^{kl}{\widehat{g}}_{lT}\), where \({\widehat{g}}_{(3)}\) denotes the spatial block \(\left( {\widehat{g}}_{kl} \right)\), and \({\widehat{g}}_{TT} = - N^{2} + {\widehat{g}}_{kl}N^{k}N^{l}\), the identities \eqref{e12} read 
\begin{equation}
{\widehat{g}}_{kl}\,{\widehat{n}}^{k}N^{l} = 0,\quad\quad\quad\quad N^{2} = {\widehat{g}}_{kl}N^{k}N^{l} + {\widehat{g}}_{kl}{\widehat{n}}^{k}{\widehat{n}}^{l},
\label{e26}
\end{equation}
 where \(\widehat{n}\) is the fixed \(\delta\)-unit coordinate vector of C4, so that \({\widehat{g}}_{kl}{\widehat{n}}^{k}{\widehat{n}}^{l}\) is its \(\widehat{g}\)-norm. The lapse is therefore fixed by the shift and the spatial metric, and \(N^{2} \geq {\widehat{g}}_{kl}{\widehat{n}}^{k}{\widehat{n}}^{l} > 0\) wherever \({\widehat{g}}_{kl}\) is positive definite.
\end{enumerate}
\end{corollary}

\begin{proof} (i) Immediate from \eqref{e12}(a) in the mostly-plus convention of C5: \({\widehat{g}}_{TT} < 0\) if and only if \(\widehat{g}\left( \widehat{n},\widehat{n} \right) > 0\), and \({\widehat{g}}_{TT} = 0\) if and only if \(\widehat{g}\left( \widehat{n},\widehat{n} \right) = 0\).

(ii) Substituting the ADM decomposition into \eqref{e12}(a) gives \(N^{2} - \widehat{g}(N,N) = \widehat{g}\left( \widehat{n},\widehat{n} \right)\); \eqref{e12}(b) is \({\widehat{g}}_{kl}{\widehat{n}}^{k}N^{l} = 0\). Directly from \eqref{e25}, the Schur complement gives \(N^{2} = r_{0}^{T}Sr_{0} + 4\left( \Omega r_{0} \right)^{T}S^{- 1}\left( \Omega r_{0} \right)\), with \(\widehat{g}(N,N) = 4\left( \Omega r_{0} \right)^{T}S^{- 1}\left( \Omega r_{0} \right)\) and \(\widehat{g}\left( \widehat{n},\widehat{n} \right) = r_{0}^{T}Sr_{0}\), in agreement.
\end{proof}

For comparison, in general relativity the lapse of isotropic Schwarzschild vanishes at \(r = GM_{\odot}/2c^{2}\) with \({\widehat{g}}_{kl}\) finite and positive definite. Under compatibility \(N^{2} > 0\) wherever \({\widehat{g}}_{kl}\) is positive definite, so a static black hole whose horizon is a Killing horizon of \(\partial_{T}\) requires \(\widehat{g}\left( \widehat{n},\widehat{n} \right) = 0\) on the horizon.

\emph{Remark} (kinematic status). With \(\mathcal{C}\) imposed it is ambiguous whether one varies \(R\lbrack g\rbrack\) freely and enforces \(\mathcal{C}\) with a multiplier, or varies within the constraint surface. Theorem~\ref{r17} and Corollary~\ref{r18} are independent of that choice, of any ansatz for the solution, of any gauge, and --- being consequences of Theorem~\ref{r9} --- of any staticity assumption.
\section{The invariant (plus-sign) condition}\label{s6}
\begin{proposition}\label{r22}
Metrics satisfying \(K^{T}gK = + g\) are those of the form \(g = \begin{pmatrix}
a & b \\
b & a
\end{pmatrix}\) with \(a,b\) symmetric: twelve components. For such metrics \(V_{+}\) and \(V_{-}\) are mutually \(g\)-orthogonal, with \(g|_{V_{\pm}} = \frac{1}{2}(a \pm b)\), so the signature is \(\operatorname{sig}(a + b) \oplus \operatorname{sig}(a - b)\). Signature \((3,3)\) occurs. The flat form \(h\) violates this condition (Proposition~\ref{r3}).
\end{proposition}

\begin{proof} For general \(g = \begin{pmatrix}
a & b \\
b^{T} & d
\end{pmatrix}\) one has \(K^{T}gK = \begin{pmatrix}
d & b^{T} \\
b & a
\end{pmatrix}\), and equality with \(g\) requires \(d = a\) and \(b = b^{T}\). With \(\partial_{u_{k}} = \frac{1}{2}\left( \partial_{x_{k}} + \partial_{\tau_{k}} \right)\), \(g\left( \partial_{u_{k}},\partial_{u_{l}} \right) = \frac{1}{4}(a + b + b + a)_{kl} = \frac{1}{2}(a + b)_{kl}\), and similarly \(\frac{1}{2}(a - b)\) on \(V_{-}\); cross terms vanish since \(g\left( \partial_{u_{k}},\partial_{v_{l}} \right) = \frac{1}{4}(a - b + b - a)_{kl} = 0\). For \(h\) one would need \(a= \mathds{1}\) and \(a= - \mathds{1}\) simultaneously.
\end{proof}

\emph{Example}. Take \(a = \mathds{1}_{3}\), \(b = 2\,\mathds{1}_{3}\), that is \(g = \begin{pmatrix}
1 & 2 \\
2 & 1
\end{pmatrix} \otimes \mathds{1}_{3}\). The \(6 \times 6\) matrix \(g\) has eigenvalues \(1 \pm 2 = 3, - 1\), each threefold; the restrictions in the \(\left( \partial_{u},\partial_{v} \right)\) basis are \(g|_{V_{+}} = \frac{3}{2}\mathds{1}_{3}\) and \(g|_{V_{-}} = - \frac{1}{2}\mathds{1}_{3}\). Both computations give signature \((3,3)\).

\begin{corollary}\label{r23}
The induced metric on \(\Sigma\) is \({\widehat{g}}_{kl} = a_{kl}\), \({\widehat{g}}_{kT} = \left( br_{0} \right)_{k}\), \({\widehat{g}}_{TT} = + r_{0}^{T}ar_{0}\). In the static sector, invariance under \(T \rightarrow - T\) forces \({\widehat{g}}_{kT} = 0\), hence \(br_{0} = 0\), whence \(N^{2} = - {\widehat{g}}_{TT} = - \,{\widehat{g}}_{kl}{\widehat{n}}^{k}{\widehat{n}}^{l} < 0\) for any positive-definite spatial metric: \(\Sigma\) is Riemannian. For example, \(a= \mathds{1}\), \(b = 0\) gives \(\widehat{g} = \delta_{4}\).
\end{corollary}

We use \(T\)-reversal because hypersurface orthogonality, in the form \({\widehat{g}}_{kT} = 0\), ordinarily requires the coordinate change \(T \rightarrow T + \zeta(x)\), which lies outside \(\mathcal{G}\) by Proposition~\ref{r16}. \(T\)-reversal is available as a discrete symmetry of the field equations: the map \((x,\tau) \mapsto (x, - \tau)\) has Jacobian \(J = \operatorname{diag}\left( \mathds{1}, - \mathds{1} \right)\) with \(J^{T}hJ = h\) and \(JKJ^{- 1} = - K\), and therefore preserves both compatibility conditions, each being quadratic in \(K\); and \({\widehat{g}}_{kT}\) is odd under it. The map \(J\) anticommutes with \(K\); the elements of \(\operatorname{Aut}(h,K)\) with \(Ar_{0} = - r_{0}\) identified in Theorem~\ref{r11} also act on \(\Sigma\) as \(T \mapsto - T\), composed with a spatial map. The same argument supplies \({\widehat{g}}_{kT} = 0\) in the static sector of the minus-sign case used in Corollary~\ref{r10}(iv).

\emph{Caution}. Non-static plus-compatible metrics can induce a Lorentzian metric on \(\Sigma\): with \(a= \mathds{1}\), \(b = 2\,\mathds{1}_{3}\), \(\widehat{g} = \begin{pmatrix}
\mathds{1}_{3} & 2r_{0} \\
2r_{0}^{T} & 1
\end{pmatrix}\) has Schur complement \(1 - 4\, r_{0}^{T}r_{0} = - 3 < 0\), hence signature \((3,1)\). The obstruction is specific to the static sector, which contains the solar system.

Both signs lock the temporal block to the spatial block, \({\widehat{g}}_{TT} = \mp {\widehat{g}}_{kl}{\widehat{n}}^{k}{\widehat{n}}^{l}\). The minus sign admits Minkowski space and forces \(\gamma_{PPN} = - 1\) or an \(O(1)\) anisotropy; the plus sign makes every static induced metric with positive-definite spatial part Riemannian.
\section{Quadratic invariants of the compatibility defect}\label{s7}
In this section \(K\) is treated as a dynamical field, and \(\mathcal{C}\) is to be enforced softly, by a potential for the defect \(M\).

\subsection{The configuration space of \(K\)}\label{s7.1}
\[\mathcal{K} =\left\{ K:K^{2}= \mathds{1},\ \operatorname{tr}K = 0 \right\} \cong \operatorname{GL}\left( 6,\mathbb{R} \right)/\left( \operatorname{GL}\left( 3,\mathbb{R} \right) \times \operatorname{GL}\left( 3,\mathbb{R} \right) \right),\quad\quad dim = 36 - 18 = 18.\]

Linearizing \(K^{2}= \mathds{1}\) gives \(\{ K,\delta K\} = 0\); in the eigenbasis with \(\delta K = \begin{pmatrix}
a & b \\
c & d
\end{pmatrix}\) this forces \(a = d = 0\), leaving \(b,c\) arbitrary: eighteen parameters.

With \(g = \begin{pmatrix}
0 & \Pi \\
\Pi^{T} & 0
\end{pmatrix}\) and \(M = K^{T}gK + g\), so \(\delta M = \delta K^{T}gK + K^{T}g\,\delta K\), and computing from \(gK = \begin{pmatrix}
0 & - \Pi \\
\Pi^{T} & 0
\end{pmatrix}\) and \(K^{T}g = \begin{pmatrix}
0 & \Pi \\
 - \Pi^{T} & 0
\end{pmatrix}\),

\begin{equation}
\delta M_{+ +} = \Pi c + (\Pi c)^{T},\quad\quad\delta M_{- -} = - \left\lbrack \Pi^{T}b + \left( \Pi^{T}b \right)^{T} \right\rbrack.
\label{e33}
\end{equation}

Only the symmetric parts enter; the kernel has dimension \(3 + 3 = 6\), and the rank is \(12 = \dim \left( \operatorname{Sym}^{2}V_{+}^{*} \oplus \operatorname{Sym}^{2}V_{-}^{*} \right)\). Consistently, the compatible structures for fixed \(g\) form \(O(3,3)/\operatorname{GL}\left( 3,\mathbb{R} \right)\), of dimension \(15 - 9 = 6\).

\subsection{The quadratic invariants}\label{s7.2}
\begin{proposition}\label{r24}
The traces \(\operatorname{tr}\left( g^{- 1}M \right)\) and \(\operatorname{tr}\left( Kg^{- 1}M \right)\) vanish identically. The space of scalars quadratic in \(M\), built covariantly from \(M\), \(g^{- 1}\) and \(K\), is one-dimensional, spanned by \(\mathcal{I \equiv}\operatorname{tr}\left\lbrack \left( g^{- 1}M \right)^{2} \right\rbrack = 2\, \operatorname{tr}\left( PM_{- -}QM_{+ +} \right),\quad\quad P = \left( \Pi^{T} \right)^{- 1},\ Q = \Pi^{- 1}.\)
\end{proposition}

\begin{proof} Any such scalar is a sum of terms \(\operatorname{tr}\left( A_{1}M \right)\operatorname{tr}\left( A_{2}M \right)\) and \(\operatorname{tr}\left( A_{1}MA_{2}M \right)\) with each \(A_{i}\) built from \(g^{- 1}\) and \(K\). With \(g^{- 1} = \begin{pmatrix}
0 & P \\
Q & 0
\end{pmatrix}\),

\[Kg^{- 1} = \begin{pmatrix}
0 & P \\
 - Q & 0
\end{pmatrix},\quad\quad g^{- 1}K = - Kg^{- 1},\quad\quad Kg^{- 1}K = - g^{- 1},\]

so only \(g^{- 1}\) and \(Kg^{- 1}\) are independent, and both are block-off-diagonal. Since \(M\) is block-diagonal, \(A_{i}M\) is block-off-diagonal and \(\operatorname{tr}\left( A_{i}M \right) = 0\), which proves the trace identities and kills every term of the first type. For the second type,

\[\operatorname{tr}\left\lbrack \left( g^{- 1}M \right)^{2} \right\rbrack= \mathcal{I},\quad\quad \operatorname{tr}\left\lbrack \left( Kg^{- 1}M \right)^{2} \right\rbrack= - \mathcal{I},\quad\quad \operatorname{tr}\left\lbrack \left( g^{- 1}M \right)\left( Kg^{- 1}M \right) \right\rbrack = 0.\]

\end{proof}
\begin{remark}[admitting the background $h$]\label{rem:h}
If the flat background $h$ is admitted as a further building block, the trace identities persist, since $h$ is compatible with $K$ and $h^{-1}M$ is again block-off-diagonal; further quadratic invariants then appear, for instance $\operatorname{tr}[(h^{-1}M)^{2}]$ and $\operatorname{tr}(g^{-1}Mh^{-1}M)$, independent of $\mathcal{I}$ when $g\neq h$. At $g=h$, the only point at which they enter Theorem~\ref{r25}, each of them reduces to $\pm\mathcal{I}$ or to zero, so any quadratic potential evaluated there is a multiple of $\mathcal{I}$. Theorem~\ref{r25} therefore holds as stated whenever that multiple is nonzero; a vanishing multiple leaves a potential of quartic or higher order, case (b) of Sec.~\ref{s7.4}.
\end{remark}

\subsection{The signature theorem, relative to a kinetic term}\label{s7.3}
In split signature natural quadratic forms on tensor bundles are frequently neutral, so the relevant quantity is the signature of the mass form relative to the kinetic form.

\begin{theorem}\label{r25}
Let \(V = \mu^{4}\mathcal{I}\) be the quadratic potential, unique up to normalization by Proposition~\ref{r24}. Call a variation \(\delta K\) of \(K\), with \(\{K,\delta K\} = 0\), a defect direction if \(g\,\delta K\) is symmetric and a compatible direction if \(g\,\delta K\) is antisymmetric. By \eqref{e33} the compatible directions form the kernel of \(\delta K \mapsto \delta M\), which is injective on the twelve defect directions.
\begin{enumerate}
\def\labelenumi{(\roman{enumi})}
\item
  As a quadratic form on \(\operatorname{Sym}^{2}V_{+}^{*} \oplus \operatorname{Sym}^{2}V_{-}^{*}\), \(\mathcal{I}\) has signature \((6,6)\); for \(\dim\mathcal{M} = 2n\) it has signature \((n(n+1)/2,n(n+1)/2)\). On the defect directions \(\mathcal{I}(\delta M) = - 4\operatorname{tr}(\delta K\,\delta K)\).
\item
  Every quadratic form in \(\delta K\) built from \(g\) and \(K\) alone, for instance \(\operatorname{tr}(\delta K\,\delta K)\) or \(g_{AC}g^{BD}\delta K_{B}^{A}\delta K_{D}^{C}\), restricts on the defect directions to a multiple of \(\operatorname{tr}(\delta K\,\delta K)\), which has signature \((6,6)\) there. Relative to such a kinetic form, nondegenerate on the defect directions, \(V\) is proportional to the kinetic form itself. The twelve defect modes then have a common mass squared, proportional to \(\mu^{4}\), and six of them have kinetic terms of the wrong sign.
\item
  Relative to any kinetic form that is positive definite as a quadratic form on field space, the mass form has six positive and six negative eigenvalues, the compatible directions being massless: for either sign of \(\mu^{4}\), \(V\) is unbounded below along six of the twelve defect directions. By (ii) such a form is not built from \(g\) and \(K\) alone. An example is \(\delta K \mapsto \mathcal{H}_{AC}\mathcal{H}^{BD}\delta K_{B}^{A}\delta K_{D}^{C}\) with \(\mathcal{H} = hJ\), where \(J\) is the \(T\)-reversal of Section~\ref{s6} and \(hJ\) is the Euclidean metric \(\sum_{k}(dx_{k}^{2} + d\tau_{k}^{2})\); on the defect directions it equals \(\operatorname{tr}(J\,\delta K\,J\,\delta K)\).
\end{enumerate}
In each case the kinetic form is a quadratic form on field space at a fixed derivative index; the contraction of the derivative indices with \(g^{- 1}\) is a separate factor, indefinite on a \((3,3)\) background.
\end{theorem}

\begin{proof} (i) In the eigenbasis \(\mathcal{I} = 2\operatorname{tr}(PM_{- -}QM_{+ +})\) vanishes on \(\operatorname{Sym}^{2}V_{+}^{*}\) and on \(\operatorname{Sym}^{2}V_{-}^{*}\). Since \(P = Q^{T}\) is invertible, \(M_{- -} \mapsto PM_{- -}Q\) maps symmetric matrices isomorphically onto symmetric matrices, so \(\mathcal{I}\) pairs the two summands nondegenerately, and a quadratic form with this property on the sum of two spaces of dimension \(n(n+1)/2\) has signature \((n(n+1)/2,n(n+1)/2)\). On a defect direction \(\Pi c\) and \(\Pi^{T}b\) are symmetric, so \eqref{e33} gives \(\delta M_{+ +} = 2\Pi c\) and \(\delta M_{- -} = - 2\Pi^{T}b\), whence \(\mathcal{I} = - 8\operatorname{tr}(bc) = - 4\operatorname{tr}(\delta K\,\delta K)\).

(ii) By a change of basis preserving \(K\) we may take \(\Pi = \frac{1}{2}\mathds{1}\) at the point. The stabilizer of \((g,K)\) is then \(\operatorname{GL}(n,\mathbb{R})\), acting by \(b \mapsto EbE^{T}\) and \(c \mapsto \left( E^{T} \right)^{- 1}cE^{- 1}\) (Proposition~\ref{r1}). Scalar matrices \(E = \lambda\mathds{1}\) send \(b \mapsto \lambda^{2}b\) and \(c \mapsto \lambda^{- 2}c\), which excludes invariant terms quadratic in \(b\) or in \(c\); the remaining invariants are the two full contractions of \(b \in V_{+} \otimes V_{+}\) with \(c \in V_{+}^{*} \otimes V_{+}^{*}\), namely \(\operatorname{tr}(bc)\) and \(\operatorname{tr}(bc^{T})\), equivalently \(\operatorname{tr}(b_{s}c_{s})\) and \(\operatorname{tr}(b_{a}c_{a})\), with \(s\) and \(a\) the symmetric and antisymmetric parts. On the defect directions \(b\) and \(c\) are symmetric, so both restrict to \(\operatorname{tr}(bc) = \frac{1}{2}\operatorname{tr}(\delta K\,\delta K)\). With \(b = (p + q)/\sqrt{2}\) and \(c = (p - q)/\sqrt{2}\) this equals \(\frac{1}{2}\left( \operatorname{tr}p^{2} - \operatorname{tr}q^{2} \right)\), of signature \((6,6)\).

(iii) By (i) and the injectivity of \(\delta K \mapsto \delta M\) on the defect directions, \(V\) has signature \((6,6)\) there and vanishes on the compatible directions; by Sylvester's law of inertia these are also the signs of its eigenvalues relative to any positive-definite kinetic form. For the example keep \(\Pi = \frac{1}{2}\mathds{1}\), so \(P = Q = 2\,\mathds{1}_{3}\). In the eigenbasis \(J\) exchanges \(V_{+}\) and \(V_{-}\) and \(\mathcal{H} = hJ = \frac{1}{2}\mathds{1}\), so the kinetic form is \(\operatorname{tr}(\delta K\,\delta K^{T}) = \operatorname{tr}(bb^{T}) + \operatorname{tr}(cc^{T})\), positive definite. Take \(b,c\) symmetric, the antisymmetric parts lying in the kernel of \eqref{e33}. Then \(J\,\delta K = \operatorname{diag}(c,b)\), hence

\[\mathcal{H}_{AC}\mathcal{H}^{BD}\partial K_{B}^{A}\,\partial K_{D}^{C} = \operatorname{tr}\left( J\partial K\, J\partial K \right) = \operatorname{tr}(\partial c)^{2} + \operatorname{tr}(\partial b)^{2},\]

positive definite on the twelve-dimensional space of symmetric pairs. Also \(M_{+ +} = c\), \(M_{- -} = - b\), so \(g^{- 1}M = \begin{pmatrix}
0 & - 2b \\
2c & 0
\end{pmatrix}\) and \(\mathcal{I} = -8\, \operatorname{tr}(bc)\). Rotating \(b = (p + q)/\sqrt{2}\), \(c = (p - q)/\sqrt{2}\) preserves the kinetic form, since \(\operatorname{tr}(\partial b)^{2} + \operatorname{tr}(\partial c)^{2} = \operatorname{tr}(\partial p)^{2} + \operatorname{tr}(\partial q)^{2}\), and gives \(\operatorname{tr}(bc) = \frac{1}{2}\left( \operatorname{tr}p^{2} - \operatorname{tr}q^{2} \right)\), whence \(V = - 4\mu^{4}\left( \operatorname{tr}p^{2} - \operatorname{tr}q^{2} \right)\).
\end{proof}

We state the result as the unboundedness of \(V\) relative to a positive-definite kinetic form, a formulation that is meaningful on a \((3,3)\) background.

\subsection{Escapes}\label{s7.4}
\paragraph*{(a) Determinantal (Born--Infeld) form.}

For \(V \propto \sqrt{\left| \det(g + \lambda M) \right|} - \sqrt{\left| \det g \right|}\) with \(X = \lambda g^{- 1}M\),

\[\sqrt{\left| \det\left( \mathds{1} +X \right) \right|} = \exp\left\lbrack \frac{1}{2}\operatorname{tr}X - \frac{1}{4}\operatorname{tr}X^{2} + O\left( X^{3} \right) \right\rbrack = 1 + \frac{1}{2}\operatorname{tr}X + \frac{1}{8}(\operatorname{tr}X)^{2} - \frac{1}{4}\operatorname{tr}X^{2} + O\left( X^{3} \right).\]

By Proposition~\ref{r24} both the linear term and the \((\operatorname{tr}X)^{2}\) term vanish, since \(\operatorname{tr}\left( g^{- 1}M \right) = 0\), leaving \(- \frac{\lambda^{2}}{4}\mathcal{I}\). The same indefiniteness follows.

\paragraph*{(b) Quartic potential.}

\(V = \mu^{4}\mathcal{I}^{2} \geq 0\) is bounded below and quartic in \(\delta K\); the twelve modes remain massless, and at quadratic order \(g\) and \(K\) are independent, as in the unenforced case. Section~\ref{s8.3} gives the consequences for a timelike-fiber reduction.

\paragraph*{(c) Derivative invariants.}

Nijenhuis-tensor terms \(\int\sqrt{|g|}\mspace{6mu}\mathcal{N}^{2}\) contain two derivatives and therefore contribute to the kinetic form.

\paragraph*{(d) A potential in the rapidity sector.}

By Proposition~\ref{r2} the rapidity directions generate the Cartan subalgebra of \(\operatorname{Aut}(h,K)\), which is the stabilizer of \(K\): \(\left\lbrack \Lambda_{\theta},K \right\rbrack = 0\). A potential built from them has zero overlap with the coset directions \(\delta K\), which satisfy \(\{\delta K,K\} = 0\).

\paragraph*{(e) One route survives.}

Introduce a second, positive-definite structure \(\mathcal{H}\), as in the generalized metric of double field theory \cite{ref4}, and write

\[V \propto \mathcal{H}^{AC}\mathcal{H}^{BD}M_{AB}M_{CD}\  \geq \ 0.\]

This is bounded below, and it is the ingredient that makes the para-Hermitian formalism work in the one setting where it demonstrably does (Section~\ref{s3.6}). The cost is twenty-one new field components and a new sector requiring physical interpretation; the theory is then specified by \((g,K,\mathcal{H})\).
\section{Weak-field consequences on the linear section}\label{s5.3}
In this section the induced metric is interpreted as the metric of a gravitational field on \(\Sigma\), with the signature and PPN conventions of C5.

\subsection{Induced metric versus Kaluza--Klein base metric}\label{s5.3a}
Ref.~\onlinecite{ref7} works with the Kaluza--Klein base metric \({\widehat{g}}_{\mu\nu}^{KK}\) defined by

\begin{equation}
ds_{6}^{2} = {\widehat{g}}_{\mu\nu}^{KK}dx^{\mu}dx^{\nu} + \gamma_{ab}\left( dy^{a} + A_{\mu}^{a}dx^{\mu} \right)\left( dy^{b} + A_{\nu}^{b}dx^{\nu} \right),
\label{e27}
\end{equation}

which differs from the induced metric \({\widehat{g}}_{\mu\nu} = ds_{6}^{2}|_{\Sigma}\) by \({\widehat{g}}_{\mu\nu} = {\widehat{g}}_{\mu\nu}^{KK} + \gamma_{ab}A_{\mu}^{a}A_{\nu}^{b}\).

The difference is quadratic in the graviphoton. For a weak-field perturbation of the flat compatible background, where \(\Pi = \frac{1}{2}\mathds{1}\) gives \(S= \mathds{1}\) and \(\Omega = 0\), both \({\widetilde{S}}_{0a} \equiv r_{0}^{T}Sr_{a}\) and \(\Omega_{kl}\) are first order in \(U\), so by Section~\ref{s8.4} the graviphoton is \(A_{\mu}^{a} = O(U)\) and the discrepancy is \(O\left( U^{2} \right)\). Since \(\gamma_{PPN}\) is defined at first order in \(U\), it is the same for either object, for sources of any symmetry. Two further remarks make the agreement exact in the sector of interest. First, in the conformally flat branch of Corollary~\ref{r10}(iv), \(S = c(x)\mathds{1}_{3}\) gives \({\widetilde{S}}_{0a} = c\, r_{0} \cdot r_{a} = 0\) by orthonormality of the triad, hence \(A_{T}^{a} = 0\) exactly. Second, in the static sector \(\Omega r_{0} = 0\) leaves \(\Omega x = w \times x\) with \(w = \lambda\widehat{n}\); let \(R\) be a reflection whose mirror plane contains \(\widehat{n}\), that is one of the transpositions identified in Theorem~\ref{r11}, with \(R\widehat{n} = \widehat{n}\) and \(\det R = - 1\). A pseudovector transforms as \(w \mapsto \left( \det R \right)Rw = - \lambda\widehat{n}\), so \(\lambda \mapsto - \lambda\), while scalar functions of \(r\) and \(\widehat{r} \cdot \widehat{n}\) are invariant; hence \(\lambda = 0\) for a source invariant under that reflection, giving \(\Omega = 0\) and \(A_{k}^{a} = 0\). Full spatial inversion, the element \(A= - \mathds{1}\), \(B = 0\) of \(\operatorname{Aut}(h,K)\), leaves a pseudovector fixed, so the reflection is the symmetry that constrains \(\lambda\). Corollary~\ref{r10} concerns the induced metric itself, the restriction of the six-dimensional metric to \(\Sigma\).

\subsection{The conformally flat branch: \(\gamma_{PPN}= -1\)}\label{s5.4}
\begin{corollary}\label{r19}
In the first branch of Corollary~\ref{r10}(iv) the induced metric is \(\widehat{g} = c(x)\left( dx^{2} - dT^{2} \right)\). The Newtonian limit \({\widehat{g}}_{TT} = - (1 - 2U)\), with \(U = GM_{\odot}/\left( rc^{2} \right)\) and \(M_{\odot}\) defined through the measured acceleration and redshift, fixes \(c = 1 - 2U\) at first order, whence \({\widehat{g}}_{kl} = (1 - 2U)\delta_{kl}\) and, comparing with the PPN form \({\widehat{g}}_{kl} = (1 + 2\gamma U)\delta_{kl}\) of C5, \(\gamma_{PPN} = - 1.\)
\end{corollary}

\begin{corollary}[straight null geodesics]\label{r20}
Deflection and Shapiro delay scale as the coefficient \(d = (1 + \gamma)/2\), which vanishes. Equivalently and more directly, \(\widehat{g} = c(x)\left( dx^{2} - dT^{2} \right)\) is conformally flat; null geodesics are conformally invariant, so light propagates on straight coordinate lines at coordinate speed unity, while massive particles feel the conformal factor and the Newtonian limit is intact.
\end{corollary}

This is the behaviour of a Nordstr\"om-type scalar theory, which predicts zero light deflection, in conflict with observation \cite{ref20}. The measured value is \(\gamma - 1 = (2.1 \pm 2.3) \times 10^{- 5}\) \cite{ref21}, that is \(d - 1 = (1.05 \pm 1.15) \times 10^{- 5}\); the prediction is \(d = 0\). The contradiction appears already at first order in \(U\).

\emph{Remark} (robustness). \(\mathcal{C}\) is linear in \(g\), hence preserved under \(g \rightarrow \Lambda_{c}^{2}g\); the identities \eqref{e12} are conformally invariant, so they hold in every conformal frame.

\subsection{The anisotropic branch: deflection equals anisotropy}\label{s5.5}
In the second branch of Corollary~\ref{r10}(iv) the spatial metric has a nonzero traceless part. Write, for a static weak field,

\begin{equation}
{\widehat{g}}_{TT} = - (1 - 2U),\quad\quad{\widehat{g}}_{kl} = (1 + 2\gamma U)\delta_{kl} + H_{kl},\quad\quad \operatorname{tr}H = 0,
\label{e29}
\end{equation}

where the first equation is the Newtonian normalization (the definition of \(U\) through the measured acceleration and redshift) and \(\gamma\) is by definition the coefficient of the isotropic part of the spatial metric, with \(H_{kl}\) its traceless anisotropic part, of order \(U\).

\begin{corollary}[anisotropy equals deflection]\label{r21}
For every static compatible metric of the form \eqref{e29}, identity \eqref{e12}(a) gives \(1 - 2U = 1 + 2\gamma U + H\left( \widehat{n},\widehat{n} \right)\), that is \(H\left( \widehat{n},\widehat{n} \right) = - 2U(1 + \gamma) = - 4U\, d,\quad\quad d \equiv \frac{1}{2}(1 + \gamma).\) The traceless anisotropy of the spatial metric along the preferred axis is therefore fixed by the coefficient \(d\): the two are the same number. The anisotropy along \(\widehat{n}\) vanishes exactly when \(d = 0\), that is \(\gamma = - 1\), the conformally flat branch.
\end{corollary}

Here \(d\) is defined by \(\frac{1}{2}(1 + \gamma)\) from the isotropic part alone. In the conformally flat branch, where \(H = 0\), it coincides with the measured deflection coefficient. In the anisotropic branch the measured deflection is \(d\) plus a direction-dependent term of order \(H/U\). Because \(H\) is traceless, its contribution to the deflection averaged over propagation directions vanishes at linear order: the direction average of any linear functional of \(H\) is an isotropic tensor proportional to \(\delta_{kl}\), and \(\delta^{kl}H_{kl} = 0\). A single-parameter fit to deflection across the whole sky therefore measures the isotropic coefficient \(d\), which licenses the substitution below.

The identity should be read as the statement that the isotropic-part coefficient and the anisotropy along \(\widehat{n}\) are the same number, so that either both vanish (the first branch, with zero deflection in every direction) or both are of order unity relative to \(2U\). The observed nonzero deflection therefore selects the second branch, whatever value is fitted for \(d\); and in the second branch, taking the solar-system measurements \cite{ref20,ref21} as fixing the sky-averaged deflection to its general-relativistic value, one has \(H\left( \widehat{n},\widehat{n} \right) = - 4U\) up to corrections of order \(10^{- 5}\). The anisotropic part of the spatial metric along \(\widehat{n}\) is then twice the magnitude of the isotropic part \(2U\) and opposite in sign, aligned with a fixed celestial direction. Within compatibility the deflection pattern therefore necessarily acquires a fractional \(O(1)\) dependence on the angle between the light path and \(\widehat{n}\), together with \(O(1)\) directional dependence of the gravitational redshift and of orbital dynamics. Global VLBI solutions fit deflection across the whole sky to a single parameter and would register such a dependence directly.

The dichotomy of Corollary~\ref{r10}(iv) is therefore quantitative: within compatibility, any light deflection at all is accompanied by an equal-order spatial anisotropy about a fixed axis.

\subsection{The vacuity escape}\label{s5.6}
For precision: compatibility preserves the Newtonian limit and the nondegeneracy of \(g\). Its effect is to lock \(g_{\tau\tau}\) to \(\mp g_{xx}\) and to fix the symmetry type of \(g_{x\tau}\) (antisymmetric for the minus sign, symmetric for the plus sign); this freezes the null cone along \(\widehat{n}\), fixes the lapse, and reduces general covariance to \(\mathcal{G}\).

The results of this section are conditional on a static weak-field solution describing the Sun, which a gravitational theory must supply for an isolated mass. Given such a solution in the compatible sector, either \(\gamma_{PPN} = - 1\) or the light cone is anisotropic about a fixed axis, and the compatible sector conflicts with the solar-system field.
\section{Conclusions}\label{s10}

A para-Hermitian metric has neutral signature (Theorem~\ref{r6}) because its eigendistributions are isotropic $n$-planes, whereas a Lorentzian metric has Witt index one; hence a Lorentzian compatible metric exists only in dimension two (Corollary~\ref{r7}), and the compatible conformal structure contains two fixed $n$-planes at every point (Corollary~\ref{r8}). The obstruction is specific to anti-invariance under a structure squaring to $+\mathds{1}$; Hermitian metrics exist in every even signature.

For sections the situation is governed by a sharp criterion. A section is free of $g$-independent null directions exactly when it is transverse to both eigendistributions (Corollary~\ref{r13}); it then has $D\leq n$, carries an unconstrained induced metric (Theorem~\ref{r12}) and, for $D=n$, recovers locally the full diffeomorphism group of the section (Remark~\ref{r15}). A section with $D>n$ contains, in each eigendistribution, a subspace of $g$-independent null vectors of dimension at least $D-n$ (Theorem~\ref{r9}). A four-dimensional Lorentzian section free of such directions therefore requires a bulk of dimension at least eight (Corollary~\ref{r13}), and $n=3$ is the unique case in which a four-dimensional section is both proper and obstructed (Remark~\ref{r14}).

In the flat $n=3$ model the linear section carries the fixed rays $\ell_{\pm}=\partial_{T}\pm\widehat{n}\cdot\partial_{x}$. The induced metrics are an eight-function family cut out by the identities \eqref{e12} (Theorem~\ref{r17}); the coordinate light speed along $\pm\widehat{n}$ is unity for every compatible metric; every static induced metric is either conformally flat or anisotropic about $\widehat{n}$ [Corollary~\ref{r10}(iv)]; $\partial_{T}$ is timelike wherever the spatial metric is positive definite, so every ergosurface or Killing horizon of $\partial_{T}$ lies in the locus $\widehat{g}(\widehat{n},\widehat{n})=0$, and the lapse is fixed by the shift and the spatial metric (Corollary~\ref{r18}). The automorphisms of the background preserving the section form, in their identity component, the two-parameter little group of the fixed null rays (Theorem~\ref{r11}), and $\operatorname{Diff}(\mathcal{M})$ is reduced to $\operatorname{Diff}(L_{+})\times\operatorname{Diff}(L_{-})$ (Proposition~\ref{r16}). Under the invariant (plus-sign) condition every static induced metric with positive-definite spatial part is Riemannian (Corollary~\ref{r23}).

Soft enforcement of compatibility through a quadratic potential in the defect yields an indefinite potential. The quadratic invariants built from $g$ and $K$ form a one-dimensional space (Proposition~\ref{r24}), spanned by a form of signature $(6,6)$ to which every kinetic form built from $g$ and $K$ is proportional on the defect directions. Six of the twelve defect modes are therefore ghosts, while relative to a positive-definite kinetic form, which requires an auxiliary structure, the potential is unbounded below along six directions (Theorem~\ref{r25}). A positive-definite auxiliary structure, as in the generalized metric of double field theory in the Riemannian case, is the remaining route among those of Sec.~\ref{s7.4}; in the minimal transverse arena, no auxiliary structure invariant under the Lorentz group of a Lagrangian Lorentzian section makes the resulting potential positive.

Interpreted physically (Sec.~\ref{s5.3} and Appendix~\ref{s8}), these results show that a construction imposing para-Hermitian compatibility on the metric seen by light and matter, on a section of dimension exceeding half the bulk dimension, has either $\gamma_{\mathrm{PPN}}=-1$ or a light cone anisotropic at the order of the Newtonian potential about a fixed axis, a lapse fixed by the shift and the spatial metric, a preferred time translation that is timelike wherever the spatial metric is positive definite, and a two-parameter residual symmetry group of the vacuum. The successful applications of para-Hermitian geometry place the physical metric in a second, positive-definite structure, independent of the compatibility condition.

\begin{acknowledgments}
The author received no funding for this work.
\end{acknowledgments}

\section*{Author Declarations}
\subsection*{Conflict of Interest}
The author has no conflicts to disclose.

\subsection*{Use of AI Tools}
The author used Claude (Anthropic; Opus and Sonnet models, versions current in August--October 2026, accessed through claude.ai) to check algebraic steps and the logical structure of the proofs, to suggest corrections to statements and proofs, to comment on the organization of the manuscript, and to edit language and formatting. The author verified every suggested change independently and takes full responsibility for all results, proofs and conclusions.

\section*{Data Availability}
Data sharing is not applicable to this article as no new data were created or analyzed in this study.

\appendix
\section{Kaluza--Klein reduction on a timelike fiber}\label{s8}
The results above apply to any construction that imposes \(\mathcal{C}\) on a spacetime metric. Two further obstructions are specific to reduction on a fiber of negative-definite signature. We state them generally. The six-dimensional model of Ref.~\onlinecite{ref7} provides a concrete instance: there \(\mathcal{M} =\mathbb{D}^{3}\) with split-complex coordinates \(\zeta_{k} = x_{k} + jc\, t_{k}\), signature \((3,3)\), fixed \(K\), four-dimensional Einstein gravity from reduction on the transverse temporal directions \(y^{1,2}\), and quantum mechanics from the non-relativistic limit of a misalignment doublet. For that construction Theorem~\ref{r11} already reduces the continuous symmetry of \(\Sigma\) to a two-parameter little group, Corollary~\ref{r10} makes light propagation either conformally flat, along straight coordinate lines, or anisotropic about \(\widehat{n}\), and Corollary~\ref{r18} confines every Killing horizon of \(\partial_{T}\) to the locus \(\widehat{g}\left( \widehat{n},\widehat{n} \right) = 0\).

\subsection{Finite fiber volume implies closed timelike curves}\label{s8.1}
Suppose one requires \(\kappa_{4} = \kappa_{6}/V_{\bot}\) and \(\hslash = f^{2}V_{\bot}\) with \(V_{\bot}\) the fiber volume, adopting \eqref{e27} with \(\gamma_{ab} = - c^{2}\delta_{ab}\), the fiber metric being negative definite because the \(y^{a}\) are linear combinations of temporal coordinates.

\begin{proposition}\label{r26}
In any such background, every curve with \(dx^{\mu} = 0\) and \(y^{a}\) varying is timelike, for any graviphoton configuration whatsoever.
\end{proposition}

\begin{proof} The base term vanishes and the fiber term reduces to \(\gamma_{ab}dy^{a}dy^{b} = - c^{2}|dy|^{2} < 0\). The graviphoton enters only through \(A_{\mu}^{a}dx^{\mu}\), which vanishes identically on such a curve.
\end{proof}

This is stronger than the statement that a twist can tilt fiber orbits, since it holds for every graviphoton configuration. Hence \(V_{\bot} < \infty\) by compactification implies closed timelike curves through every vacuum point, while \(V_{\bot} = \infty\) implies \(\kappa_{4} = 0\), so that four-dimensional gravity decouples, and a divergent \(\hslash = f^{2}V_{\bot}\).

A finite volume could in principle be obtained on a non-compact fiber, via a normalizable transverse zero mode with \(V_{\bot} = \int d^{2}y\,\left| f_{0}(y) \right|^{2} < \infty\). Ref.~\onlinecite{ref7} describes \(V_{\bot} = M_{lock}^{- 2}\) as ``the regularized fiber volume set by the locking length,'' which presupposes such a mechanism. A potential for the rapidity fields gives mass to functions on \(\mathcal{M}\), and the coordinates \(y^{a}\) remain non-compact directions of the manifold. Section~\ref{s8.2} identifies the domain of validity of the localization escape independently.

\begin{remark}[the same requirement underlies a discrete mass tower]\label{r27}
The dichotomy of this section applies directly to any construction that obtains a discrete mass spectrum from modes normalizable on extra temporal directions. Such a construction requires that the eigenvalue problem

\begin{equation}
\left( \partial_{t_{1}}^{2} + \partial_{t_{2}}^{2} + \partial_{t_{3}}^{2} \right)\psi_{n} = - m_{n}^{2}\,\psi_{n}
\label{e40}
\end{equation}

possess a discrete spectrum of eigenfunctions normalizable in the measure \(dt_{1}dt_{2}dt_{3}\). Both the equation and the normalization requirement are explicit in the earlier constructions \cite{ref8} and are reused in Ref.~\onlinecite{ref9}. The operator on the left is the flat Laplacian on the temporal directions, and it is elliptic for the same reason that the fiber momenta enter \eqref{e41} with the sign opposite to the standard Kaluza--Klein case: the temporal block of the metric is definite. On \(\mathbb{R}^{3}\) the flat Laplacian has purely continuous spectrum, so a discrete tower requires either compactness of the temporal directions or an explicit function of the temporal coordinates in the operator.
\end{remark}

The two routes have different costs. Compactness places closed timelike curves through every point of the vacuum (Proposition~\ref{r26}). A confining function of the \(t_{k}\) remains possible, and structures of the required form appear in Ref.~\onlinecite{ref10}: the Gaussian profiles \(e^{- \alpha_{g}r_{t}^{2}}\) in the transverse temporal variables \(\left( t_{2},t_{3} \right)\), with \(r_{t}^{2} = t_{2}^{2} + t_{3}^{2}\), of Eqs.~(43)--(45) there are the eigenfunctions of a harmonic operator in those two variables, and Eq.~(7h) there introduces a conformal factor exponential in \(R^{2} = t_{1}^{2} + t_{2}^{2} + t_{3}^{2}\). To confine, such a term would have to enter the full three-dimensional wave operator \eqref{e40} explicitly, and the exponent of the conformal factor would need the sign that makes it decay. This route has its own cost: any function of the \(t_{k}\) in the operator breaks invariance under translation in the temporal coordinates, and with it the conservation of the energy conjugate to those translations. It also introduces a preferred origin of temporal coordinates, which (Ref.~\onlinecite{ref8}, Fig.~1) identifies as the ``origin of time.'' A discrete tower on non-compact temporal directions is therefore available at the price of temporal translation invariance, on which the same papers rely for their conservation laws (Ref.~\onlinecite{ref8}, Eqs.~(11)--(13)). In Ref.~\onlinecite{ref7} the temporal directions are non-compact and the only potential is a function of the rapidity fields, which by the argument above leaves the coordinates \(y^{a}\) untouched.

\subsection{The tower is unbounded below}\label{s8.2}
For a bulk scalar of mass \(m_{\Phi}\) obeying \(g^{AB}\nabla_{A}\nabla_{B}\Phi = m_{\Phi}^{2}\Phi\) on the locked background, with \(\widehat{g}\) of signature \((3,1)\) and \(\gamma^{ab} = - c^{- 2}\delta^{ab}\), expanding \(\Phi \propto \phi(x)e^{ik \cdot y}\) gives \(\gamma^{ab}\partial_{a}\partial_{b}e^{ik \cdot y} = + \left( k^{2}/c^{2} \right)e^{ik \cdot y}\) and hence

\begin{equation}
m_{4D}^{2}(k) = m_{\Phi}^{2} - \frac{k^{2}}{c^{2}}.
\label{e41}
\end{equation}

The sign is opposite to the standard Kaluza--Klein case, a direct consequence of the fiber being timelike. On a compact fiber of radius \(R\), \(m_{n}^{2} = m_{\Phi}^{2} - n^{2}/\left( R^{2}c^{2} \right) \rightarrow - \infty\); on a non-compact fiber \(k\) is continuous and \(m^{2}\) is unbounded below at every energy.

Three consequences. (i) The truncation to \(y\)-independent fields discards an infinite tower of tachyonic modes whose instability rates grow without bound. The discarded modes are the fastest-growing in the theory, so the truncation removes precisely the dominant dynamics. (ii) The sign with which \(\gamma^{ab}k_{a}k_{b}\) enters \eqref{e41} is fixed by the signature of \(\gamma\). A warp factor changes the transverse eigenvalue problem and leaves that sign as it is, so the tower stays unbounded below. This also closes the localization escape of Section~\ref{s8.1}. (iii) A potential in the rapidity sector enters \eqref{e41} as a mass term, for the reason given in Section~\ref{s8.1}, and the derivative term \(-k^{2}/c^{2}\) keeps its sign.

This is the obstruction that motivated the \(Sp\left( 2,\mathbb{R} \right)\) gauging of the two-time program \cite{ref22}. Independently, evolution in signature \((3,3)\) is ultrahyperbolic, and a well-posed initial-value problem requires data subject to nonlocal constraints \cite{ref23,ref24}.

\subsection{Ghosts if compatibility is dropped}\label{s8.3}
If \(\mathcal{C}\) is abandoned, general covariance is restored and the constraints derived from \(\mathcal{C}\) above are lifted. Since \(\gamma_{ab}\) is negative definite, the reduced kinetic term \(- \frac{1}{4}\gamma_{ab}F_{\mu\nu}^{a}F^{b\,\mu\nu}\) carries the wrong overall sign and the graviphotons are ghosts. Gravitationally coupled ghosts drive vacuum decay into ghost--normal pairs; for a Lorentz-invariant scalar ghost with gravitational-strength coupling, the induced diffuse gamma-ray background bounds the effective cutoff near the MeV scale \cite{ref25}. The transfer of this bound to a Kaluza--Klein vector ghost in a \((3,3)\) bulk remains to be derived, and we use the bound only qualitatively.

\subsection{An algebraic condition on \texorpdfstring{\(\left( g,K \right)\)}{(g,K)} constrains metric components only}\label{s8.4}
Reference~\onlinecite{ref7}, Appendix~A, removes these ghosts by constraints, relating metric components to matter-field gradients, that are said to follow from \(\mathcal{C}\); the erratum \cite{refCorr} corrects this, and the reason is general. \(\mathcal{C}\) is an algebraic condition on \(g\) alone, with \(K\) fixed, and the relations it implies are the twelve pointwise linear relations \(g_{+ +} = g_{- -} = 0\) among metric components (Lemma~\ref{r5}). A relation involving matter-field gradients therefore requires an additional dynamical input.

\(\mathcal{C}\) also leaves the graviphoton field strength \(F_{\mu\nu}^{a}\) free. Reading the graviphoton off \eqref{e24}, with \(\gamma_{ab} = - r_{a}^{T}Sr_{b}\) and \({\widetilde{S}}_{0a} = r_{0}^{T}Sr_{a}\),

\[\gamma_{ab}A_{T}^{b} = - {\widetilde{S}}_{0a},\quad\quad\gamma_{ab}A_{k}^{b} = - 2\Omega_{kl}r_{al},\]

a generic \(x\)-dependent configuration with \(dA \neq 0\). In every branch the vector sector therefore retains configurations on which the kinetic term of Section~\ref{s8.3} has the wrong sign. Whether the nine-component compatible theory of Section~\ref{s5} propagates negative-norm modes is a separate dynamical question, which Theorems~\ref{r11} and \ref{r17} make moot.
\section{Relation to a published \texorpdfstring{\((3,3)\)}{(3,3)} construction}\label{sApp7}
This appendix collects the consequences of the results above for the six-dimensional construction of Ref.~\onlinecite{ref7}, which is by the present author. The corrections themselves are stated in the erratum \cite{refCorr}; here they are related to the general results.

\subsection{Rapidity fields as Cartan directions}\label{sApp7a}
\begin{proposition}\label{r2}
Under polar decomposition \(E = Re^{s}\) in \(\operatorname{GL}\left( 3,\mathbb{R} \right)\), the compact factor acts as the simultaneous rotation \(\zeta_{k} \mapsto R_{kl}\zeta_{l}\) of spatial and temporal modes, and the diagonal symmetric generators \(s = \operatorname{diag}\left( \theta_{k} \right)\) act as \(\zeta_{k} \mapsto e^{j\theta_{k}}\zeta_{k}\), where \(\zeta_{k} = x_{k} + j\tau_{k}\) and \(j^{2} = + 1\). The rapidity fields of Ref.~\onlinecite{ref7} are the Cartan directions of \(\operatorname{Aut}(h,K)\), transforming under the compact factor by conjugation, \(s \mapsto RsR^{T}\).
\end{proposition}

\subsection{Consequences of Theorem~\ref{r11}}\label{sApp7b}
Three consequences.

\textbf{1.} Ref.~\onlinecite{ref7}, Sec.~2.2, states that the locked submanifold ``is Minkowski space \(\mathbb{R}^{1,3}\).'' That statement holds for the induced metric. The automorphisms of the six-dimensional structure that preserve \(\Sigma\) form, in their identity component, the two-parameter group \(SO(2)_{\widehat{n}} \times SO(1,1)_{\widehat{n}}\) of Theorem~\ref{r11}.

\textbf{2.} This reduction is a Lorentz violation of order unity, with a fixed preferred axis \(\widehat{n} = (1,1,1)/\sqrt{3}\). The anisotropic branch of Corollary~\ref{r10}(iv) is its shadow; the underlying fact is kinematic.

\textbf{3.} The surviving \(SO(2)_{\widehat{n}}\) rotates the fiber coordinates \(y^{a} = r_{a} \cdot \tau\), which form a vector doublet. By Proposition~\ref{r2} the rapidities are Cartan directions \(s = \operatorname{diag}\left( \theta_{k} \right)\), on which an automorphism \(R\) acts by conjugation, \(s \mapsto RsR^{T}\). The normalizer of the Cartan subalgebra in \(O(3)\) is the group of signed permutation matrices, which induces on it the Weyl group \(S_{3}\); within \(SO(2)_{\widehat{n}}\), the elements that map diagonal matrices to diagonal matrices are therefore the rotations by \(2\pi m/3\), the three-cycles of \(S_{3}\). Explicitly, decompose the traceless symmetric \(3 \times 3\) matrices into \(SO(2)_{\widehat{n}}\) charge eigenspaces, with \(e_{1} = r_{1}\) and \(e_{2} = r_{2}\),

\[Y_{0} = \frac{3\widehat{n}{\widehat{n}}^{T}- \mathds{1}}{\sqrt{6}},\quad Y_{1}^{(i)} = \frac{\widehat{n}e_{i}^{T} + e_{i}{\widehat{n}}^{T}}{\sqrt{2}},\quad Y_{2}^{(1)} = \frac{e_{1}e_{1}^{T} - e_{2}e_{2}^{T}}{\sqrt{2}},\quad Y_{2}^{(2)} = \frac{e_{1}e_{2}^{T} + e_{2}e_{1}^{T}}{\sqrt{2}},\]

of charges \(0,1,2,2\). For \(D_{\alpha} = \frac{1}{\sqrt{2}}\operatorname{diag}( - 1,1,0)\),

\[\langle D_{\alpha},Y_{0}\rangle = 0,\quad\langle D_{\alpha},Y_{1}^{(1)}\rangle = \sqrt{\frac{2}{3}},\quad\langle D_{\alpha},Y_{1}^{(2)}\rangle = 0,\quad\langle D_{\alpha},Y_{2}^{(1)}\rangle = 0,\quad\langle D_{\alpha},Y_{2}^{(2)}\rangle = - \sqrt{\frac{1}{3}},\]

with \(\frac{2}{3} + \frac{1}{3} = 1 = \operatorname{tr}D_{\alpha}^{2}\) as a check, so

\begin{equation}
D_{\alpha} = \sqrt{\frac{2}{3}}\, Y_{1}^{(1)} - \sqrt{\frac{1}{3}}\, Y_{2}^{(2)},
\label{e20}
\end{equation}

a mixture of charge one and charge two. A rotation by \(\varphi\) about \(\widehat{n}\) rotates the two pieces by \(\varphi\) and \(2\varphi\), and the image is diagonal exactly when \(\varphi = 2\pi m/3\). Two conclusions follow. The group acting on the misalignment doublet \((\alpha,\beta)\) is \(S_{3}\), realized on \(\psi = \alpha + i\beta\) as \(D_{3} \subset O(2)\), with three-cycles \(\psi \mapsto e^{\pm 2\pi i/3}\psi\) and the transposition \(\theta_{1} \leftrightarrow \theta_{2}\) as \(\psi \mapsto - \bar{\psi}\). And \(SO(2)_{\widehat{n}}\) carries \(\operatorname{diag}\left( \theta_{k} \right)\) out of the space of diagonal matrices, so a field content on which the residual continuous symmetry acts must enlarge the three-rapidity content of Ref.~\onlinecite{ref7}. Every traceless diagonal matrix is orthogonal to \(Y_{0}\), and by \eqref{e20} the doublet has nonzero components of both charge one and charge two, so the smallest \(SO(2)_{\widehat{n}}\)-invariant space containing the misalignment doublet is the four-dimensional sum of the charge-one and charge-two subspaces; invariance under the full compact factor \(O(3)\) requires the five-dimensional symmetric traceless representation. Any continuous internal symmetry invoked on the doublet, for instance to supply a conserved measure, is therefore an additional postulate.

\emph{Remark.} Consequence~3 uses the adjoint law \(s \mapsto RsR^{T}\), which Proposition~\ref{r2} forces: the \(\theta_{k}\) are boost rapidities attached to individual split-complex coordinates, hence Cartan parameters of \(\operatorname{Aut}(h,K)\). A coordinate-vector law would make the doublet pure charge one and admit a \(U(1)\); within the construction it would be an additional postulate. In the earlier constructions \cite{ref8,ref9,ref10} the objects rotated by the temporal rotation group are the coordinates \(t_{k}\) themselves, which form a genuine vector triplet; consequence~3 therefore concerns the rapidity fields of Ref.~\onlinecite{ref7}.

\subsection{Relation to the erratum}\label{s8.5}
The erratum \cite{refCorr} lists the corrections to Ref.~\onlinecite{ref7}. The results above supply them in general form: the symmetry of \(\Sigma\) (consequence~1) from Theorem~\ref{r11}, with the null rays \(\ell_{\pm}\) in the \(\left( T,\widehat{n} \right)\) plane fixed for every compatible \(g\) by Theorem~\ref{r9}; the induced weak field from Corollaries~\ref{r10} and \ref{r18} and Section~\ref{s5.3}; the graviphoton constraints from Section~\ref{s8.4}; the fiber volume from Proposition~\ref{r26}; the Kaluza--Klein spectrum from Section~\ref{s8.2}; the residual diffeomorphism group from Proposition~\ref{r16}; and the imaginary unit from paragraph~(iv) of Section~\ref{s9}.

\subsection{Interpretation of the automorphism group}\label{s9}
Propositions~\ref{r1} and \ref{r2} are independent of \(\mathcal{C}\) and stand as stated. Their interpretation involves the following distinctions.

\paragraph*{(i) Unbroken residual symmetry.}

The identity component of the \(\Sigma\)-preserving subgroup is \(SO(2)_{\widehat{n}} \times SO(1,1)_{\widehat{n}}\) (Theorem~\ref{r11}) --- the little group of the fixed null rays \(\ell_{\pm}\).

\paragraph*{(ii) Spontaneously broken generator.}

The diagonal boost \(\zeta_{k} \mapsto e^{j\vartheta}\zeta_{k}\), that is \(A = \cosh\vartheta\,\mathds{1}\) and \(B = \sinh\vartheta\,\mathds{1}\), is an automorphism that moves \(\Sigma\): \(B\) has rank three, and Theorem~\ref{r11} requires rank at most one for the elements preserving \(\Sigma\). Its action on the rapidity fields is the shift \(\theta_{k} \mapsto \theta_{k} + \vartheta\), which moves any locked configuration and is therefore spontaneously broken. The unbroken group is the null little group of (i), and the diagonal boost is a broken generator.

\paragraph*{(iii) The compact factor acts on the fiber coordinates.}

\(SO(2)_{\widehat{n}}\) rotates the fiber coordinates \(y^{a} = r_{a} \cdot \tau\), a genuine vector doublet of charge one. On the misalignment fields \((\alpha,\beta)\) the acting group is \(S_{3}\), realized on \(\psi = \alpha + i\beta\) as \(D_{3} \subset O(2)\), by consequence~3 of Theorem~\ref{r11} and the decomposition \eqref{e20}; \(SO(2)_{\widehat{n}}\) itself carries the three-rapidity configurations out of the space of diagonal matrices.

\paragraph*{(iv) The imaginary unit.}

Since \(K^{2} = + \mathds{1}\), the restriction of \(K\) to any \(K\)-invariant subspace has eigenvalues \(\pm 1\) and squares to \(+ \mathds{1}\). The imaginary unit, with \(i^{2} = - 1\), is therefore an additional complex structure on the misalignment plane \((\alpha,\beta)\), available as on any oriented Euclidean plane and chosen independently of \(K\) \cite{refCorr}.

\end{document}